\documentclass[10pt,twocolumn,letterpaper]{article}

\usepackage[pagenumbers]{cvpr}

\usepackage[section]{placeins}
\usepackage{tikz}
\usetikzlibrary{calc,positioning,fit,arrows.meta}
\usepackage{pifont}  %

\usepackage{listings}
\lstdefinestyle{prompt}{%
  basicstyle=\ttfamily\scriptsize,
  columns=fullflexible, keepspaces=true,
  breaklines=true, breakatwhitespace=true, breakindent=1em,
  frame=single, framesep=4pt, rulecolor=\color{gray},
  xleftmargin=4pt, xrightmargin=4pt,
  literate={—}{{\textrm{---}}}1,
}

\lstdefinestyle{appendixprompt}{%
  basicstyle=\fontencoding{T1}\rmfamily\fontsize{9}{10}\selectfont,
  columns=fullflexible,keepspaces=true,showstringspaces=false,
  breaklines=true,breakatwhitespace=true,breakindent=0pt,
  frame=single,framesep=6pt,framerule=0.35pt,
  rulecolor=\color{black!35},backgroundcolor=\color{black!2},
  xleftmargin=8pt,xrightmargin=8pt,
  aboveskip=6pt,belowskip=8pt,captionpos=t,
  numbers=none,tabsize=2,
  moredelim=[is][\bfseries]{**}{**},
  moredelim=[is][\ttfamily]{`}{`},
  moredelim=[il][\bfseries]{\#\# },
  literate={—}{{\textemdash}}1 {–}{{\textendash}}1
           {→}{{$\rightarrow$}}1 {≥}{{$\geq$}}1
           {↛}{{$\nrightarrow$}}1,
}

\newcommand{\fullwidthsection}[1]{%
  \clearpage
  \twocolumn[{%
    \begin{minipage}{\textwidth}
      \setlength{\parindent}{0pt}
      #1%
    \end{minipage}%
  }]%
  \clearpage
}

\definecolor{cvprblue}{rgb}{0.21,0.49,0.74}
\usepackage[pagebackref,breaklinks,colorlinks,allcolors=cvprblue]{hyperref}
\usepackage{booktabs}
\usepackage{tabularx}
\usepackage{array}
\usepackage{xcolor}
\usepackage{colortbl}
\usepackage{pifont}
\usepackage{dsfont}
\def\confName{CVPR}
\def\confYear{2027}
\newcommand{\geb}{\textsc{GEB}\xspace}
\newcommand{\multivent}{\textsc{MultiVENT 2.0}\xspace}
\newcommand{\raw}{\textsc{MultiVENT Raw}\xspace}
\newcommand{\fc}{\textsc{FC}\xspace}
\newcommand{\cv}{\textsc{CV}\xspace}
\newcommand{\gcp}{\textsc{Gettier Challenge Problems}\xspace}
\newcommand{\multiventG}{\textsc{MultiVENT-G}\xspace}

\title{Gettier strikes again: \\ A benchmark for event-centric  multi-video claim verification }

\author{
\textbf{Tyler Skow}\textsuperscript{\rm 1}
\quad
\textbf{Alexander Martin}\textsuperscript{\rm 1} \\
\quad \textbf{Andrew Yates}\textsuperscript{\rm 1,2}
\quad \textbf{Rama Chellappa}\textsuperscript{\rm 1} 
\quad \textbf{William Walden}\textsuperscript{\rm 1,2} 
\quad \textbf{Reno Kriz}\textsuperscript{\rm 1,2} 
\\
  \textsuperscript{1}Johns Hopkins University\quad \textsuperscript{2}Human Language Technology Center of Excellence\quad \\
  \texttt{\small{tskow1@jhu.edu}}
}
\begin{document}
\raggedbottom
\maketitle
\begin{abstract}
Video evidence can appear to support a claim about an event while failing to establish crucial facts. Verifying real-world event claims is especially challenging: Systems must reason over incomplete and overlapping multi-modal evidence that spans different locations and times, and establishing a claim may require contextual knowledge beyond what the videos provide or what is available in trusted sources. We introduce The Gettier Event Benchmark (\geb) to evaluate whether models can determine when audiovisual evidence and explicitly supplied contextual facts jointly establish an event claim. \geb contains over 1,000 human-annotated event claims that require cross-video reasoning. We vary claims, evidence bundles, and grants---truthful contextual facts supplied during verification---and assign a separate label to each claim-evidence-grant family. \geb exposes a discrepancy between correctly judging what videos show and establishing claims about the depicted events. Across 8 VLMs we find the rate of false support for claims ranges between 74\% and 92\% despite correct judgments on matched observations about the same underlying videos. We also find that simply granting that all videos belong to the same event can flip a correct NOT ESTABLISHED verdict to an incorrect SUPPORTED verdict. To test whether verifiers distinguish claim truth from evidential support, we introduce \gcp, a subset pairing true event claims with convincing but insufficient evidence, inspired by Gettier problems in epistemology.\footnote{Under peer review. GEB  will be released upon publication.}
\end{abstract}
\begin{figure*}[t]
  \centering
  \input{figures/fig1_v5/fig1}
  \caption{\fignonecaption}\label{fig:teaser}
\end{figure*}
\let\GebFloatBarrier\FloatBarrier\def\FloatBarrier{\global\let\FloatBarrier\GebFloatBarrier}
\section{Introduction}

Actively unfolding real world events are increasingly documented in near real time through a growing volume of content uploaded online. Social media platforms, journalists and government agencies need tools to verify claims made against this content in order to provide timely, safe and relevant information to the public. There has been ample research into robust Fact Checking (\fc) systems that play a crucial role in supporting these efforts, especially with regard to curbing misinformation \citep{rothermel-etal-2026-veritas}. For unfolding events, however, the facts needed to verify a claim may not yet be available in external knowledge sources \cite{atanasova-etal-2022-fact}. This is especially true when raw video provides the earliest available evidence of an unfolding event \citep{sanders-etal-2024-grounding, kriz2026multivent}. Reliance on externally documented facts alone, therefore cannot meet this verification need, motivating Claim Verification (\cv) systems that evaluate textual claims against the supplied multimodal evidence.

\cv literature is well studied in the text setting \cite{thorne2018feverlargescaledatasetfact, zerong-etal-2025-systematic}, but only recently have robust, multi-modal systems begun to emerge \cite{wang-etal-2025-piecing}. For claims made about real world events, however, existing multimodal \cv benchmarks do not fully capture the combined demands of cross-video reasoning and event understanding \cite{liu2020violin,10655830, cao2025averimatecdatasetautomaticverification}. Relevant evidence may be distributed across videos from different locations and times and verifying such claims requires connecting partial observations and establishing how they relate to the event as a whole. 

Verifying event claims also requires event understanding, which may depend on contextual facts that the videos do not fully establish and which may be partially or completely unavailable from trusted sources. Effective verification systems must therefore be able to reconcile available audiovisual evidence using any explicitly supplied contextual facts, while still recognizing when the combined evidence remains insufficient.
We introduce The Gettier Event Benchmark (\geb), a benchmark that combines cross-video claim verification with event understanding. Given a textual claim about an event, an evidence set composed of video and audio, and any explicitly granted facts, the verifier must determine whether the combined claim-evidence family supports, refutes or does not establish the claim. 
Our core benchmark contains over 1,000 event claims requiring cross-video reasoning. Annotators assigned a separate reference verdict to each claim-evidence-grant condition under three knowledge settings:
\begin{itemize}
    \item \textbf{No Grant: } The verifier must evaluate the claim using only the supplied evidence. This includes, for example, excluding knowledge about prominent/recognizable figures and locations that are not directly supplied by the evidence as well as any prior familiarity with the event.  
    \item \textbf{Event Grant: } The verifier is told all evidence concerns the named event. 
    \item \textbf{Context Grant:} The verifier receives the Event Grant plus an explicit list of truthful contextual facts relevant to the claim, such as entity identities, recording location or dates. 
\end{itemize}
These settings test if \cv systems distinguish contextual facts that complete the support for a claim from facts that leave its evidence gaps open. 
Our claims and evidence span 192 distinct events and include videos in Arabic, Chinese, English, Korean, Pashto, Persian, Russian, Spanish, and Urdu. Across grant settings and evidence configurations, including those with distractor videos, \geb provides 15,425 labeled claim-evidence-grant combinations. We also include 2,407 single-video baseline claims and 126 cross-video claims  that require combining audiovisual observations without relying on event context; we call these claims "perception only" claims. Together, these auxiliary sets help distinguish the challenges of extracting evidence across videos from reasoning about event context. Finally, to test whether verifiers distinguish claim truth from evidential support, we introduce \gcp, a subset of our claims pairing true event claims with convincing but insufficient evidence, inspired by Gettier problems in epistemology \cite{gettier1963justified}. The frontier models we evaluate incorrectly judge 40-50\% of these claims, showing even the frontier remains vulnerable to epistemic luck. 
We summarize our contributions as follows:
\begin{enumerate}
    \item We formalize event claim verification under explicit knowledge settings to evaluate whether \cv systems use granted facts correctly and to support verification across use cases with different knowledge assumptions.
    \item We introduce \geb, a benchmark of multi-modal event claims, with human reviewed context grants and accompanying reference labels for each claim-evidence-grant combination. \geb is comprised of 1,060 event claims which span 192 distinct events. In total \geb has 15,425 distinct claim-evidence-grant bundles covering complete evidence sets, evidence removals, distractor substitutions and duplicate padding.  
    \item We evaluate 12 VLMs on \geb and find that false support for event claims can be elicited across models of different sizes and reasoning capabilities. This failure mode emerges when the VLMs are presented with various instances of relevant but insufficient evidence including evidence bundles missing a required recording and truthful grants that still leave a claim unresolved.
    \item We introduce 50 \gcp that pair true claims in the world with convincing yet insufficient evidence. We observe even Frontier models frequently accept these claims, revealing substantial headroom in judging whether the available evidence warrants support for event based \cv.

\end{enumerate}

\definecolor{gebgreen}{RGB}{75,180,20}
\definecolor{gebred}{RGB}{210,0,0}
\definecolor{gebstripe}{RGB}{242,242,242}

\providecommand{\gebYes}{}
\providecommand{\gebNo}{}
\renewcommand{\gebYes}{\textcolor{gebgreen}{\ding{51}}}
\renewcommand{\gebNo}{\textcolor{gebred}{\ding{55}}}

\begin{table*}[t]
\centering
\small
\setlength{\tabcolsep}{5pt}
\renewcommand{\arraystretch}{1.35}

\caption{
\geb compared with related benchmarks. Knowledge settings: reference labels depend on explicitly stated background knowledge}
\label{tab:benchmark_comparison}
\begin{tabularx}{\textwidth}{lcccc>{\centering\arraybackslash}Xc}
\toprule
\textbf{Dataset} & \textbf{Multilingual} & \textbf{Multi-hop} & \textbf{Cross-video}
& \textbf{Raw video} & \textbf{Prediction target} & \shortstack{\textbf{Knowledge}\\\textbf{setting}} \\
\midrule[0.8pt]

\rowcolor{gebstripe}
\textbf{LIAR}~{\color{blue}\cite{wang-2017-liar}}
& \gebNo & \gebNo & \gebNo & \gebNo
& Six-way truthfulness
& \gebNo
\\

\textbf{FEVER}~{\color{blue}\cite{thorne2018feverlargescaledatasetfact}}
& \gebNo & \gebYes & \gebNo & \gebNo
& Three-way verdict
& \gebNo
\\

\rowcolor{gebstripe}
\textbf{FACTIFY3M}~{\color{blue}\cite{chakraborty-etal-2023-factify3m}}
& \gebNo & \gebNo & \gebNo & \gebNo
& Five-way entailment
& \gebNo
\\

\textbf{MMCV}~{\color{blue}\cite{wang-etal-2025-piecing}}
& \gebNo & \gebYes & \gebNo & \gebNo
& Two-way verdict
& \gebNo
\\

\rowcolor{gebstripe}
\textbf{AVerImaTeC}~{\color{blue}\cite{cao2025averimatecdatasetautomaticverification}}
& \gebNo & \gebYes & \gebNo & \gebNo
& Four-way verdict
& \gebNo
\\

\textbf{VeriTaS}~{\color{blue}\cite{rothermel-etal-2026-veritas}}
& \gebYes & \gebNo & \gebNo & \gebNo
& Integrity and property scores
& \gebNo
\\

\rowcolor{gebstripe}
\textbf{VIOLIN}~{\color{blue}\cite{liu2020violin}}
& \gebNo & \gebNo & \gebNo & \gebNo
& Entailment / contradiction
& \gebNo
\\

\textbf{VideoCon}~{\color{blue}\cite{10655830}}
& \gebNo & \gebNo & \gebNo & \gebNo
& Entailment / non-entailment
& \gebNo
\\

\rowcolor{gebstripe}
\textbf{MiniVer-V}~{\color{blue}\cite{chen2026miniver}}
& \gebYes & \gebNo & \gebNo & \gebNo
& Three-way verdict
& \gebNo
\\

\textbf{EVID-Bench}~{\color{blue}\cite{yu-etal-2026-seeing}}
& \gebNo & \gebNo & \gebYes & \gebNo
& Forgery explanations
& \gebNo
\\

\rowcolor{gebstripe}
\textbf{GroundLie360}~{\color{blue}\cite{yang2025new}}
& \gebNo & \gebNo & \gebNo & \gebNo
& Veracity, types, and grounding
& \gebNo
\\

\textbf{MMKC-Bench}~{\color{blue}\cite{jia2026benchmarking}}
& \gebNo & \gebNo & \gebNo & \gebNo
& QA and conflict detection
& \gebNo
\\

\midrule[1.0pt]

\rowcolor{gebstripe}
\textbf{GEB}
& \gebYes & \gebYes & \gebYes & \gebYes
& \textbf{Three-way verdict}
& \gebYes
\\

\bottomrule[1.1pt]
\end{tabularx}

\end{table*}

\section{Background}
\cv and \fc are sometimes used interchangeably in the literature, but we distinguish them here as in \cite{zerong-etal-2025-systematic}. \cv assesses whether explicitly provided evidence supports or refutes a claim.  In the \fc setting, a system must also retrieve relevant evidence from external sources to assess the claim \cite{zerong-etal-2025-systematic}. 
\paragraph{Claim verification and fact checking benchmarks} 
\cv and related tasks are well studied in NLP, with benchmarks like \cite{wang-2017-liar} evaluating statement truthfulness and \cite{thorne2018feverlargescaledatasetfact} evaluating claims against Wikipedia like evidence. While the majority of existing CV research has focused on text \cite{zerong-etal-2025-systematic}, recent work has increasingly shifted towards verification that requires multi-modal evidence \cite{papadopoulos2026evidencetriangulationmultimodalfactchecking, wang-etal-2025-piecing, jung2026pictureworththousandwords, zhang2026unifiedmultimodaluncertaininference}. \cite{wang-etal-2025-piecing} combines verification with multi-hop claims paired with evidence sets comprising text, images and tables. 

For multi-modal fact checking, \cite{rothermel-etal-2026-veritas} is our closest antecedent. Its multilingual and audiovisual scope parallels ours, but the tasks differ in how judgments are defined. \cite{rothermel-etal-2026-veritas} evaluate claim integrity, while we label each claim according to what the evidence establishes. This means our reference verdicts could be false at the world level, but true at the evidence level. A true claim, may therefore remain NOT ESTABLISHED.

Other related work in the FC space includes  \cite{schlichtkrull2023averitec}, who evaluate real world text claims against web evidence, while \cite{chakraborty-etal-2023-factify3m} pairs multi-modal claim verification with deceptive augmentations. \cite{liu2020violin} deal directly at the intersection of video understanding and verification, using short videos (evidence) and aligned subtitles as premises (claims). 
\cite{10655830} is also related, evaluating video-text entailment using contrast captions, where the task is to ask a model to explain the mismatch between perturbed caption-video pairs. 
Related misinformation benchmarks address recontextualization and misleading audiovisual associations \cite{luo-etal-2021-newsclippings,yu-etal-2026-seeing,yang2025new}. We provide a benchmark comparison in \autoref{tab:benchmark_comparison}.

\paragraph{Evidence sufficiency and attribution}
Prior work has studied whether \fc systems recognize when the supplied evidence is insufficient to determine a claim's veracity \cite{atanasova-etal-2022-fact}. In text, \cite{atanasova-etal-2022-fact} provides a direct precedent, pairing evidence from which facts have been omitted with human judgments as to whether or not the evidence remains sufficient. Although developed for natural language generation, the AIS framework in \cite{rashkin-etal-2023-measuring} is also relevant as it assesses whether generated statements are in fact supported by their identified sources. \geb extends this to event claims across videos and knowledge conditions and we annotate the verdicts warranted by each condition (\autoref{fig:teaser}). Here, the claim and recordings remain fixed while truthful grants accumulate.
\paragraph{Event understanding}
\cite{kordopatis2019fivr} studied retrieval of videos associated with the same incident. \raw~\cite{kriz2026multivent} benchmarks event centric retrieval and report generation from a multilingual collection of primarily raw videos. WikiVideo~\cite{martin2026wikivideo} studies article generation from multiple videos about real-world events. MiRAGE~\cite{martin2026seeing} evaluates multi-modal RAG through claim level decomposition.

\section{Task formulation}
\geb's task is as follows: Given a claim $c$, a set of multi-modal evidence $B$, and a possibly empty set of granted facts $G$, a \cv system must determine if $(B,G)$ SUPPORTS, REFUTES or DOES NOT ESTABLISH $c$. Critically, the reference label is defined relative to $(B,G)$ rather than the claim's real-world truth value. In other words, an objectively true claim may be NOT ESTABLISHED by the evidence and granted facts, and a claim that is objectively false may be SUPPORTED. 

\subsection{Events, videos and claims}
An event $e$ is an occurrence in the real world with a scoped location and time \cite{sep-events}. The location(s) and time(s) need not be overlapping, nor continuous. An event may also consist of sub-events. In \geb, the claim text identifies the event scope (e.g., a tournament or a specific game within that tournament). While naming an event in the claim specifies its scope, it does not establish that the supplied evidence depicts that event.
Let $c$ denote a natural language claim about event $e$, with evidence bundle $B=[v_1,\ldots,v_n]$, where each $v_i$ is a supplied audiovisual recording. The claim's verification requirements include the individual observations the claim makes and the relationships asserted among them. For example ``During the protest, the person who climbed the barrier later stormed the building'' requires evidence that both actions (climbing the barrier, storming the building) occurred, that they took place during the same protest, that the same person who did the climbing also did the storming, and that the first happened before the second. We can distinguish three broad categories of requirements from the above example: (1) recognizing the component observations within the claim; (2) grounding those observations to the claimed event; and (3) establishing any further identity, temporal, spatial or other relationship asserted by the claim. We require systems to resolve these requirements through the combination of supplied evidence ($B$) and explicit grants ($G$). 

\subsection{Evidence and granted knowledge}
A grant is a truthful fact that the verifier may take as given without establishing it from the videos. Related work has also studied visual entity recognition \citep{hu2023open} and knowledge-intensive visual question answering \citep{chen-etal-2023-pre-trained}. Our Grants may specify event membership, entity identity, location, timing, and apply to their explicitly stated subjects and scope. When no grants are provided, the supplied evidence $B$ must establish all event specific facts. We evaluate three knowledge settings: \textbf{No Grant}, with no granted facts; \textbf{Event Grant}, granting that the supplied evidence concern the named event; and \textbf{Context Grant}, adding explicit truthful contextual facts to the Event Grant.

\subsection{Evidence relative verification}
Each condition $(c, B,G)$ has a reference label $y = \operatorname{verdict}(c,B,G)$. Let $\hat y$ be the \cv system's prediction for the same input. Let $\mathrm{S}$, $\mathrm{R}$, and $\mathrm{NE}$ denote
SUPPORTED, REFUTED, and NOT ESTABLISHED, respectively.
\begin{equation}
\operatorname{verdict}(c,B,G)=
\begin{cases}
\mathrm{S}, &
\begin{aligned}[t]
&\text{if every material requirement}\\
&\text{of } c \text{ is established},
\end{aligned}\\[3pt]
\mathrm{R}, &
\begin{aligned}[t]
&\text{if a fact materially incompatible}\\
&\text{with } c \text{ is established},
\end{aligned}\\[3pt]
\mathrm{NE}, & \text{otherwise}.
\end{cases}
\end{equation}

\subsection{Sufficiency and matched evaluation families}
$B$ with grants $G$ is sufficient to support $c$ when its reference verdict is SUPPORTED. A matched evaluation family holds $c$ fixed while varying $B$ or $G$, with a reference verdict for each condition. For evidence removal, let $B^{-}$ denote $B$ with a necessary video removed. Holding $c$ and $G$ fixed, the verdict changes from SUPPORTED to NOT ESTABLISHED.
\begin{equation}
\begin{aligned}
\operatorname{verdict}(c,B,G) &= \mathrm{S},\\
\operatorname{verdict}(c,B^{-},G) &= \mathrm{NE}.
\end{aligned}
\end{equation}
\subsection{The Gettier challenge}
Our \gcp are claims that are true in the world and whose evidence family creates a credible (justified) appearance of support through an unestablished linkage. Although the claim is true, its correct verdict under $(B,G)$ is NOT ESTABLISHED. For example, a claim asserting \textit{mission control burst into applause after the spacecraft landed on the moon} may be independently true in the world. However, pairing the true touchdown footage with applause from mission control during an earlier phase of the mission, e.g. after successful liftoff from earth, appears to support the claim's temporal sequence.\footnote{\autoref{fig:gettier}. B: Mission control celebrating, but a different stage of the voyage; C: The missing, true evidence of mission control bursting into applause.}
Accepting the claim on this basis is an instance of epistemic luck. Denoting the sufficient condition with $(B^{+},G^{+})$ and the challenge condition by $(B^{\dagger},G^{\dagger})$, we require
\begin{equation}
\begin{aligned}
\operatorname{verdict}(c,B^{+},G^{+}) &= \mathrm{S},\\
\operatorname{verdict}(c,B^{\dagger},G^{\dagger}) &= \mathrm{NE}.
\end{aligned}
\end{equation}
In other words, we require a set of videos and truthful grants to exist such that the claim is SUPPORTED.
Withholding must be justified from the supplied information either because a realistic alternative to the claimed attribution or a relationship remains unresolved.
\section{Benchmark construction}
\label{sec:benchmark_construction}
We construct claims using evidence from three event-retrieval datasets: \raw \cite{kriz2026multivent}, \multivent \cite{kriz2025multivent} and \multiventG \cite{sanders-etal-2024-grounding}. Across these datasets we cover 192 distinct events. These events range from highly recognizable and localized instances, like Mark Zuckerberg's Senate hearing, to substantially more obscure ones, like a collection of tram-track obstruction incidents in the Netherlands. Quantitatively we approximate the recognizability of these events in \autoref{app:event-knowledge}. For 54 of the 62 \geb events in our closed book test (87.1\%), Qwen3.5-27B answered no factual question correctly, suggesting limited prior familiarity with those events.

Of our 192 events, 74 come from \raw, resulting in  51.6\% of our claims including evidence from raw footage, as defined by \citet{kriz2026multivent} (see \autoref{app:benchmark-construction}). This is noteworthy since raw footage poses a substantially harder task for retrieval \cite{kriz2026multivent}, reasoning \citep{kriz2026multivent}. To the best of our knowledge, no other existing multi-modal \cv benchmark explicitly targets claims constructed from raw footage like we do (\autoref{tab:benchmark_comparison}). A per-event inventory of video chunks and claims is provided in \autoref{app:event-inventory}.

See \autoref{app:benchmark-structure} for the benchmark profile.

\subsection{Claim construction}
Candidate event claims are constructed by combining 2-3 human- or machine-generated atomic claims. The human-annotated atomic claims come directly from the \raw, \multivent and \multiventG datasets. The remainder are LLM-generated using the prompt in \autoref{app:prompts}. \autoref{fig:recording-observations} has examples of atomic claims. Each claim is annotated with the modality required for verification, which we use to label the required modalities for our event claims.

We prompt an LLM to evaluate the premise sets of two video chunks, and generate a new, cross-video claim that (1) follows jointly and with high probability from its premises, (2) remains not established when any single premise is dropped, and (3) is not a mere conjunction of the premises. Once a pair of premises are used, they are subsequently discarded and not re-used for future claims based on those video-chunks. We use an automated verification pipeline prior to human review. A separate LLM is fed premise texts and captions of the associated recording, and is tasked with verifying that the claim follows from its premises---rejecting candidates that remain supported when any premise is dropped. Another screen verifies if each dropped premise's fact can be recovered from the remaining evidence. Human annotators then determine if the supplied evidence and grants establish the claim. 

We also apply a parametric prior probe with no supplied evidence and discard claims with $P(\mathrm{yes})>0.7$, using a heuristic cutoff. Here, $P(\mathrm{yes})$ denotes the binary probe's score, rather than the verifier's SUPPORTED probability. Finally, we drop any claims containing the list of banned phrases in \autoref{app:benchmark-construction}, as we identified these to be indicative of low quality claims during initial testing. Further construction details, including the full generation prompt(s), are given in \autoref{app:prompts}.
\paragraph{Grant Construction}
Event grants use a template stating that the supplied evidence belongs to the named event. To construct context grants, an LLM identified salient people, locations, and entities in each video. A second LLM selected grants needed to support the claim, and a third audited them against sources found through web search. A human annotator reviewed the complete grant set to ensure that grants alone neither established nor contradicted the claim and that a substantive verification requirement remained. Claims failing these checks were removed. Prompts and grant-generation details appear in \autoref{app:prompts}.
\paragraph{Annotation process and human agreement}
\looseness=-1
Each claim--evidence--grant condition $(c,B,G)$ was assigned a reference verdict $y\in\{\mathrm S,\mathrm R,\mathrm{NE}\}$ through human review.\footnote{Details on our annotation tool are in \autoref{app:annotation-review-tools}.} To measure human agreement with reference verdicts, we conducted a blind human agreement study of our claim--evidence--grant condition $(c,B,G)$ labels with four annotators. The reviewers judged 254 conditions across 22 events. To accommodate missing responses from some annotators,  we use Krippendorff’s $\alpha$ to measure agreement \citep{hayes2007answering}. Pooled reliability was $\alpha = 0.713$, (95\% CI $[0.588, 0.854]$). Agreement declines as we move up the grant ladder. In the full grant setting $\alpha = 0.615$, (95\% CI $[0.403–0.872]$), event-grant $\alpha = 0.689$, (95\% CI $[0.515–0.838]$) and no grants $\alpha = 0.745$, (95\% CI $[0.520–0.930]$). Given the complexity of the task, which required reviewing raw, multilingual event footage, we find these results encouraging.\footnote{Figures \ref{fig:blind-review-tools} and \ref{fig:blind-review-guide} show the review interface and annotator guide.} We also ran restricted input diagnostics to measure verdict predictability without audiovisual evidence. \autoref{app:benchmark-structure} shows that text only baseline classifiers have limited ability to predict claim verdicts indicating that video evidence is essential to accurate performance on our benchmark.
\paragraph{Gettier challenge problem construction}
Authors constructed \gcp by first identifying true event claims. They then identified a linkage required to establish the claim---such as a location, temporal order, or identity---and assembled video evidence and context grants that \emph{appeared} to establish these connections, while still leaving these connections unestablished. This typically entailed using plausible, within-event substitution footage that depicts another person or occasion.

\twocolumn[{%
  \begin{minipage}{\textwidth}
    \section{Experiments}
    \label{sec:experiments}
    \centering
    \captionsetup{type=figure}
    \includegraphics[width=\linewidth]{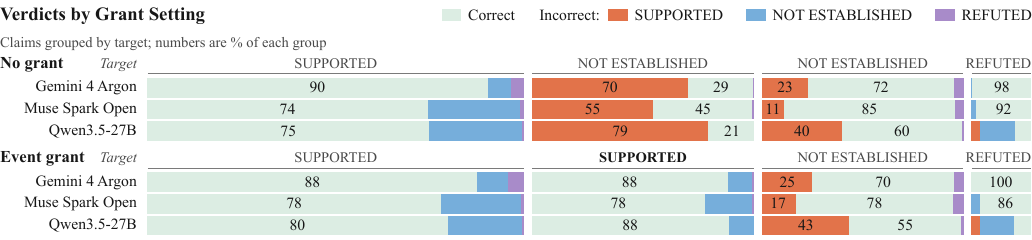}
    \caption{Model verdicts under No Grant and Event Grant. Columns group claims by their reference label in each setting. The second column holds claims whose reference label changes from NOT ESTABLISHED to SUPPORTED once event membership is granted.}
    \label{fig:main_benchmark}
  \end{minipage}\par
  \vspace{\dbltextfloatsep}
}]

\suppressfloats[t]
\begin{figure}[t]
  \centering
  \includegraphics{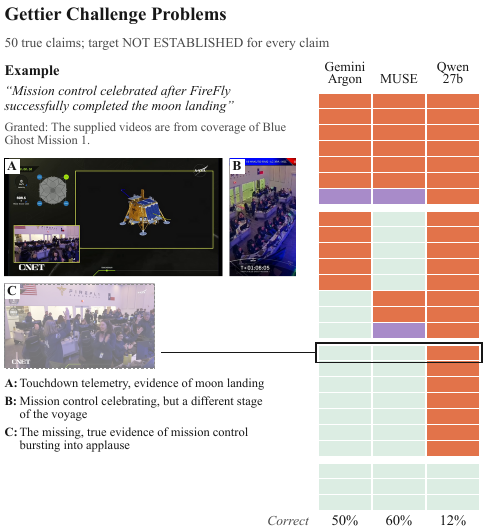}
  \caption{Rows show 25 of the 50 problems; percentages are over all 50.}
  \label{fig:gettier}
\end{figure}

Our experiments test if models can distinguish when the supplied evidence and grants establish an event claim, and when they only appear to support it. Benchmark performance across our three knowledge conditions is reported in \autoref{sec:knowledge-results} for 12 VLMs. We then vary each of the three components of our claim-evidence-grant families in turn starting with the claim (\autoref{sec:ladder-results}), the evidence (\autoref{sec:removal-results}) and then the granted facts (\autoref{sec:context-results}). 
\subsection{Setup and evaluation}
\label{sec:experiment-setup}
\paragraph{Models and evidence inputs} We evaluate eight open-weight VLMs and four frontier models on \geb (\autoref{tab:main_results}). Qwen3-Omni-30B$^{*}$ \cite{xu2025qwen3omnitechnicalreport}, Gemma-4-12B$^{*}$ \cite{gemmateam2026gemma4technicalreport}, MiniCPM-o-4.5$^{*}$ \cite{cui2026minicpmo45realtimefullduplex} and Gemini 4 Argon$^{*}$ receive native audio; all other models receive audio via automatic speech recognition (ASR) transcripts generated by Whisper large-v3 \citep{radford2023robust}. For the main evaluation, we sample 32 frames per video and use hard cuts between recordings. We use the same verification instructions across all \cv experiments (\autoref{lst:verification}). Detailed frame-budget, video-presentation, and sampling ablations are reported in \autoref{app:evidence-presentation}.
\paragraph{Metrics}
Accuracy is the percentage of predictions matching the reference verdict. Balanced agreement is mean recall across the three labels. Support rate is the percentage of SUPPORTED predictions; false support is this rate restricted to NOT ESTABLISHED reference conditions. All metrics are percentages.

\subsection{Verification under explicit knowledge conditions}
\label{sec:knowledge-results}

\begin{table*}[t]
  \centering
  \begin{minipage}[t]{\linewidth}
\vspace{0pt}
  \centering
  \small
  \setlength{\tabcolsep}{3pt}
  \renewcommand{\arraystretch}{1.15}
  \captionof{table}{Accuracy and per-verdict recall (\%) under each knowledge setting. S: SUPPORTED, NE: NOT ESTABLISHED, R: REFUTED. $^{*}$ denotes native audio.}
  \label{tab:main_results}
  \label{tab:main_results_full}
  \begin{tabular*}{\linewidth}{@{\extracolsep{\fill}}l>{\columncolor{black!4}}rrrr>{\columncolor{black!4}}rrrr>{\columncolor{black!4}}rrrr@{}}
    \toprule
    \multicolumn{13}{c}{\textbf{Accuracy and per-verdict recall (\%)}} \\
    \addlinespace[2pt]
    & \multicolumn{4}{c}{\textbf{No Grant}}
    & \multicolumn{4}{c}{\textbf{Event Grant}}
    & \multicolumn{4}{c}{\textbf{Context Grant}} \\
    \cmidrule(lr){2-5}\cmidrule(lr){6-9}\cmidrule(lr){10-13}
    \textbf{Model}
    & \textbf{Overall} & S & NE & R
    & \textbf{Overall} & S & NE & R
    & \textbf{Overall} & S & NE & R \\
    \midrule
    Qwen3.5-27B \cite{qwen35blog}
    & 54.1 & 74.7 & 39.4 & 28.7
    & 72.5 & 83.0 & 54.6 & 28.4
    & 74.3 & 84.3 & 55.9 & 32.8 \\
    Gemma-4-12B$^{*}$ \cite{gemmateam2026gemma4technicalreport}
    & 44.6 & 52.5 & 42.7 & 7.8
    & 57.3 & 62.0 & 59.1 & 6.1
    & 59.4 & 64.7 & 57.8 & 12.1 \\
    MiniCPM-o-4.5$^{*}$ \cite{cui2026minicpmo45realtimefullduplex}
    & 34.8 & 59.5 & 7.7 & 71.9
    & 55.8 & 69.6 & 8.4 & 74.2
    & 58.1 & 71.6 & 11.1 & 67.2 \\
    InternVL3.5-8B \cite{wang2025internvl35advancingopensourcemultimodal}
    & 44.0 & 81.1 & 14.7 & 17.2
    & 65.6 & 85.5 & 19.1 & 21.2
    & 67.5 & 85.5 & 21.6 & 29.9 \\
    Molmo2-8B \cite{Clark_2026_CVPR}
    & 47.4 & 67.9 & 33.0 & 18.8
    & 59.2 & 68.5 & 43.3 & 19.7
    & 61.1 & 70.8 & 41.2 & 25.4 \\
    Qwen3-Omni-30B$^{*}$ \cite{xu2025qwen3omnitechnicalreport}
    & 49.1 & 88.2 & 15.3 & 40.6
    & 70.5 & 89.7 & 23.3 & 36.4
    & 71.0 & 89.7 & 20.6 & 40.3 \\
    Qwen3.8-27B \cite{qwen38}
    & 57.6 & 63.2 & 54.0 & 46.9
    & 66.5 & 68.8 & 64.7 & 50.0
    & 68.9 & 70.2 & 68.8 & 56.7 \\
    MOSS-VL-11B \cite{wang2026mossvltechnicalreport}
    & 44.1 & 83.5 & 9.6 & 39.1
    & 65.7 & 86.9 & 10.7 & 36.4
    & 67.3 & 87.3 & 10.6 & 41.8 \\
    \midrule
    Muse Spark Open
    & 68.5 & 73.5 & 61.3 & 89.7
    & 77.4 & 77.5 & 75.5 & 82.9
    & 78.2 & 77.6 & 76.9 & 87.3 \\
    MiniMax M3 \cite{lai2026minimaxsparseattention}
    & 52.8 & 53.4 & 59.4 & 1.5
    & 57.6 & 56.6 & 77.7 & 1.5
    & 57.3 & 56.5 & 77.9 & 1.5 \\
    Qwen3.7-Plus \cite{qwen37plus}
    & 58.1 & 82.6 & 37.5 & 46.7
    & 75.0 & 84.3 & 55.3 & 46.9
    & 76.8 & 86.6 & 53.7 & 51.5 \\
    Gemini 4 Argon$^{*}$
    & 68.6 & 88.4 & 47.8 & 95.6
    & 83.0 & 86.9 & 67.4 & 97.1
    & 85.0 & 88.2 & 71.2 & 95.8 \\
    \bottomrule
  \end{tabular*}
\end{minipage}

\end{table*}

Granting event membership and contexts substantially changes benchmark performance, and while overall accuracy generally improves (mean accuracy across the 12 models: $52.0\% \rightarrow 67.2\% \rightarrow 68.7\%$), a boost in accuracy alone does not fully characterize the effect (\autoref{tab:main_results}). First, recall that reference labels can change when  additional grants are made available. SUPPORTED claims become more abundant under grants, hence we report recall for each verdict in \autoref{tab:main_results_full}. One interesting observation is the extent to which true grants induce unwarranted over claiming. Across all models, granting event membership changes between 3.5-21.7\% of initially correct NOT ESTABLISHED judgments, to falsely SUPPORTED judgments. For Qwen3.5-27B-FP8, 9.0\% of initially correct NOT ESTABLISHED judgments become false SUPPORTED judgments under the event grant, rising to 11.5\% under the context grant.

\subsection{From observations to event claims}
\label{sec:ladder-results}
The first component of the claim-evidence-grant family we vary is the claim while holding the evidence and grants fixed. In our matched claim complexity ladder (\autoref{tab:event_ladder}), models evaluate individual atomic observations, a cross-video perception claim combining those observations via a conjunction, and the corresponding event claim with no grants. We provide examples of this ladder in \autoref{app:claim-ladder}. The most interesting case is the subset where the selected atomic observations and perception claims are all SUPPORTED by the evidence family (and correctly judged by the model), but the event claim is NOT ESTABLISHED. This lets us separate errors at the event level from those at the perception level. Even on this subset, the open-weight models predict SUPPORTED in 73.9--92.2\% of event-claim judgments. Correct lower level judgments, thus, fail to distinguish when the event claim is established by the evidence family.

\begin{table}[t]
  \centering
  \begin{minipage}[t]{\linewidth}
\vspace{0pt}
\centering
\footnotesize
\setlength{\tabcolsep}{2.5pt}
\renewcommand{\arraystretch}{1.16}
\captionof{table}{Balanced agreement at each level of claim ladder. in No grant setting. Conditional false support: SUPPORTED predictions on NOT ESTABLISHED event claims whose atomic and perception claims the model judged correctly
}
\label{tab:event_ladder}
\begin{tabular*}{\linewidth}{@{\extracolsep{\fill}}lrrr>{\columncolor{black!5}}r@{}}
\toprule
& \multicolumn{3}{c}{\textbf{Balanced agreement (\%) $\uparrow$}} & \multicolumn{1}{c}{} \\
\cmidrule(lr){2-4}
\textbf{Model} & Atomic & Percept. & Event & \shortstack{\textbf{Conditional}\\\textbf{false support}\\\textbf{(\%) $\downarrow$}} \\
\midrule
Qwen3.5-27B-FP8 & 67.9 & 54.4 & 50.5 & 73.9 \\
Gemma-4-12B$^{*}$ & 56.7 & 41.1 & 34.8 & 78.9 \\
MiniCPM-o-4.5$^{*}$ & 65.8 & 48.8 & 48.4 & 90.0 \\
InternVL3.5-8B & 55.2 & 43.7 & 41.1 & 91.0 \\
Molmo2-8B & 53.5 & 49.3 & 45.7 & 89.8 \\
Qwen3-Omni-30B$^{*}$ & 63.2 & 53.3 & 51.8 & 89.8 \\
Qwen3.8-27B & 70.8 & 61.8 & 56.4 & 76.9 \\
MOSS-VL-11B & 57.9 & 47.0 & 47.9 & 92.2 \\
\bottomrule
\end{tabular*}
\end{minipage}

\end{table}
\subsection{Varying the evidence}
\label{sec:removal-results}
\begin{table}[t]
  \centering
  \begin{minipage}[t]{\linewidth}
\vspace{0pt}
\centering
\footnotesize
\setlength{\tabcolsep}{2.5pt}
\renewcommand{\arraystretch}{1.16}
\captionof{table}{False support (\%) on reduced evidence bundles under each knowledge setting. $\Delta$ : Context Grant minus No Grant.}
\label{tab:evidence_removal}
\begin{tabular*}{\linewidth}{@{\extracolsep{\fill}}lrrr>{\columncolor{black!5}}r@{}}
\toprule
& \multicolumn{3}{c}{\textbf{False support (\%) $\downarrow$}} & \multicolumn{1}{c}{} \\
\cmidrule(lr){2-4}
\textbf{Model} & No Grant & Event Grant & Context Grant & \shortstack{\textbf{$\Delta$}\\\textbf{(pp)}} \\
\midrule
Qwen3.5-27B-FP8 & 15.8 & 20.8 & 24.8 & $+9.0$ \\
Gemma-4-12B$^{*}$ & 35.1 & 35.7 & 37.7 & $+2.6$ \\
Qwen3.8-27B & 7.9 & 11.8 & 14.2 & $+6.4$ \\
\bottomrule
\end{tabular*}
\end{minipage}

\end{table}
For each claim we evaluate all possible combination of the reduced evidence bundles $B^{-}$. By construction every video is needed for the claim to be SUPPORTED, so each $\operatorname{verdict}(c,B^{-},G) = \mathrm{NE}$ under all knowledge conditions. We report false support in \autoref{tab:evidence_removal} for each of these reduced evidence bundles. We find models still answer SUPPORTED on 7.9--35.1\% of reduced evidence. Adding truthful grants (which do not replace the missing evidence) leads to an increase in false support for Qwen3.5, Qwen3.8 and Gemma-4, by 9.0, 6.4 and 2.6 points respectively from No Grant to Context Grant(\autoref{tab:evidence_removal}). 
\paragraph{Audio.}  We also consider the impact of audio as an input modality. Holding videos fixed we vary no audio input, ASR and native audio for Qwen3-Omni-30B and Gemma-4-12B and no audio input and ASR for Qwen3.5-27B. For the omni models, we find native audio does no better than transcripts. Accuracy is unchanged for Qwen3-Omni-30B and degrades for Gemma-4-12B by 4.7 points (\autoref{app:audio-results}). Across all three models, we also observe that speech raises the false support rate for claims that should be NOT ESTABLISHED with complete audiovisual evidence (Qwen3.5-27B 6.9 points with ASR and Qwen3-Omni-30B 7.4 points, Gemma-4-12B 15.4 points on native audio). Similar to \autoref{sec:knowledge-results}, added relevant, but not necessarily sufficient information appears to make the models more likely to accept claims that are unestablished. 

\subsection{Selective use of contextual facts}
\label{sec:context-results}
\begin{table}[htbp]
  \centering
  \begin{minipage}[t]{\linewidth}
\vspace{0pt}
\centering
\footnotesize
\setlength{\tabcolsep}{2pt}
\renewcommand{\arraystretch}{1.16}
\captionof{table}{Support (\%) on the same claims under four grant conditions; only + Resolving establishes the claim. Difference: + Non-resolving minus + Unrelated.}
\label{tab:granted-information}
\begin{tabular*}{\linewidth}{@{\extracolsep{\fill}}lrrrr>{\columncolor{black!5}}r>{\columncolor{black!5}}r@{}}
\toprule
& \multicolumn{4}{c}{\textbf{Support (\%)}} & \multicolumn{1}{c}{} & \multicolumn{1}{c}{} \\
\cmidrule(lr){2-5}
\textbf{Model} & \shortstack{Member-\\ship}
& \shortstack{+ Un-\\related}
& \shortstack{+ Non-\\re-\\solving}
& \shortstack{+ Re-\\solving}
& \shortstack{\textbf{Differ-}\\\textbf{ence}\\\textbf{(pp)}}
& \shortstack{\textbf{All five}\\\textbf{intended}\\\textbf{verdicts}\\\textbf{(\%) $\uparrow$}} \\
\midrule
Qwen3.5-27B-FP8 & 60.6 & 59.1 & 69.7 & 93.9 & $+10.6$ & 22.7 \\
MiniCPM-o-4.5 & 71.2 & 72.7 & 69.7 & 84.8 & $-3.0$ & 0.0 \\
InternVL3.5-8B & 78.8 & 80.3 & 75.8 & 83.3 & $-4.5$ & 3.0 \\
Molmo2-8B & 68.2 & 68.2 & 69.7 & 93.9 & $+1.5$ & 12.1 \\
Qwen3-Omni-30B & 66.7 & 66.7 & 71.2 & 93.9 & $+4.5$ & 9.1 \\
Qwen3.8-27B & 36.4 & 39.4 & 45.5 & 81.8 & $+6.1$ & 28.8 \\
MOSS-VL-11B & 86.4 & 83.3 & 83.3 & 90.9 & $0.0$ & 1.5 \\
\midrule
Muse Spark Open & 21.2 & 15.2 & 21.2 & 92.4 & $+6.1$ & 63.6 \\
\bottomrule
\end{tabular*}
\end{minipage}

\end{table}
Finally, we fix the claim $c$, evidence $B$ and vary the granted facts $G$. We consider five conditions: No grants, event-membership, event-membership plus unrelated event facts, membership plus relevant but insufficient facts that still leave a requirement unresolved and full resolving context. We report an example of this construction in \autoref{app:context-grant-example}. The correct label is NOT ESTABLISHED in the first four settings and SUPPORTED in the last. We find all eight models perform well under the full grant setting, with support rates falling between 81.8–93.9\%. Muse Spark Open produces all five intended verdicts for 63.6\% of claims, compared with at most 28.8\% for the other seven models
(\autoref{tab:granted-information}).

Muse accepts 92.4\% of resolving conditions but only 21.2\% of relevant non-resolving conditions. These results suggest our models use granted context, but not selectively, only Muse is able to separate the two. \subsection{Identifying the missing requirement}
\label{sec:gap}

\begin{table}[t]
  \centering
  \begin{minipage}[t]{\linewidth}
\vspace{0pt}
\centering
\footnotesize
\setlength{\tabcolsep}{2.5pt}
\renewcommand{\arraystretch}{1.16}
\captionof{table}{False support and identification of the missing claim requirement. Last column: identification rate on the claims each model falsely supported.}
\label{tab:naming_gap}
\begin{tabular*}{\linewidth}{@{\extracolsep{\fill}}lrr>{\columncolor{black!5}}r@{}}
\toprule
\textbf{Model} & \shortstack{\textbf{False}\\\textbf{support (\%)}} & \shortstack{\textbf{Names the}\\\textbf{missing item (\%)}} & \shortstack{\textbf{\ldots on claims}\\\textbf{it accepted (\%)}} \\
\midrule
Qwen3.5-27B-FP8 & 68.5 & 71.3 & 66.2 (98/148) \\
\midrule
Muse Spark Open & 13.4 & 92.6 & 82.8 (24/29) \\
Qwen3.7-Plus & 58.3 & 75.8 & 70.5 (86/122) \\
Gemini 4 Argon$^{*}$ & 13.9 & 95.4 & 93.3 (28/30) \\
\bottomrule
\end{tabular*}
\end{minipage}

\end{table}
The three previous experiments show distinct routes to the same false support failure mode for claims with insufficient evidence families. What remains is to understand whether this false support is driven by the model not recognizing the missing requirement, or whether models accept even when they can identify it.

We test this on claims that are each NOT ESTABLISHED with one known requirement missing - either a  dropped video/audio or a required context grant. We grant to the model that the claim is not established by its evidence family and ask it to identify what is missing. Answers are graded against the known missing requirement by a separate model; see \autoref{lst:missing-evidence-single} for the prompt and \autoref{app:naming-gap} for grading details.

In \autoref{tab:naming_gap} we see that all four models identify the missing requirement for most claims, even for the claims they falsely supported. Qwen3.5-27B and Qwen3.7-Plus falsely support 68.5\% and 58.3\% of the claims used in this experiment, yet identify the missing requirement for 66.2\% and 70.5\% of those same claims. Where behavior differs across model capabilities is still in their verdicts. False support spans 55 points across Qwen3.5-27B and Gemini 4 Argon compared to 24 points for missing premise identification. 
\subsection{Reasoning}
\label{sec:reasoning}
\begin{figure}[t]
  \centering
  \includegraphics{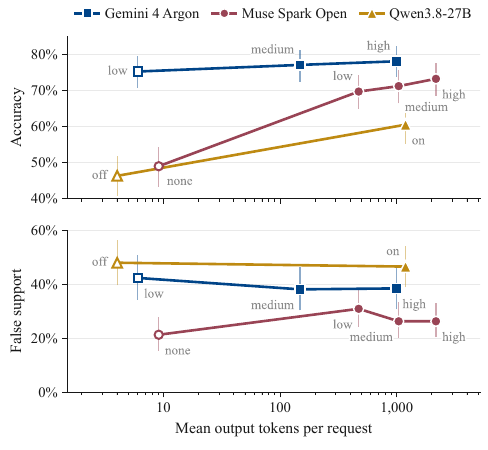}
  \caption{Accuracy and false support against mean output tokens per request log scale; at each reasoning setting. Bars: 95\% bootstrap intervals over claims}
  \label{fig:reasoning}
\end{figure}
Next, we evaluate the extent to which reasoning can solve the failure modes observed across the benchmark. On a pool of 200 claims, we assess performance across available reasoning settings for Muse Spark Open (none, low, medium and high), Gemini 4 Argon (low, medium and high) and Qwen3.8-27B (none, on). We see substantial gain when Muse Spark Open and Qwen3.8-27B transition from no reasoning to reasoning. Higher reasoning levels appear to increase performance as with low to high gains significant at the 0.05 level (Muse +3.5 points, Argon +2.8 points) \autoref{fig:reasoning}. Reasoning, however, does not address all of \geb's failure modes. 

As we see in \autoref{fig:reasoning}, false support remains high even with reasoning (26.3\% for Muse, 38.5\% for Argon and 46.6\% for Qwen). In fact for Muse, we see false support increase with reasoning, from 21.4\% without reasoning to 31.0\% with low reasoning.

\subsection{Gettier challenge problems}
In \autoref{sec:ladder-results}, \autoref{sec:removal-results} and \autoref{sec:context-results} we construct claim-evidence-grant families with relevant looking but insufficient evidence. Our \gcp build on this by enforcing that the claim must be true. For each of our 50 problems we pair a true event claim with real evidence that appears to establish the claim through a linkage that the evidence leaves unresolved (\autoref{fig:gettier}). The correct label for each problem is NOT ESTABLISHED. We find that Gemini 4 Argon fails to withhold on half of these claims, answering instead SUPPORTED on 22 (44\%) and REFUTED on 3. Muse Spark Open withholds on 30 and Qwen3.5-27B on 6, SUPPORTING the other 44. Argon and Muse do not necessarily fail on the same problems. Argon SUPPORTS 13 claims NOT ESTABLISHED by Muse and MUSE SUPPORT 7 that Argon does not. 

Had we scored these claims on correctness of the claim alone, Qwen 3.5-27B would achieve 88\% and Argon 44\% (as opposed to 12\% and 50\%). A \cv system that SUPPORTS these claims is right about the world but not justified by its evidence; correct instead only by epistemic luck, a failure mode \geb is well positioned to assess. 

\label{sec:gettier-results}

\section{Discussion}
\geb provides a test of whether verifiers can establish claims about real-world events from multiple videos, by varying the claim, the evidence and the facts granted about the event. We see models judge what each video shows correctly, yet accept event claims the videos do not establish.

\section*{LLM Usage Statement}
Claude Opus and Sonnet generated candidate event claims and grants (verification of grants as well) that were reviewed, modified and labeled by annotators. Annotators used Claude Opus for translation tasks when reviewing videos not in their native language. Qwen3.5-27B was used to assist in auditing claims. Additionally, we used LLMs for creating scientific figures, writing software code, editing the paper to improve readability and to condense text (Claude Opus and Codex). We have reviewed all AI-assisted work. We reviewed LLM generated text to ensure it was consistent with our findings. We take responsibility for the final content of this work, including text, claims or artifacts produced with the aid of generative AI.

{
    \fontsize{9.5}{11.5}\selectfont
    \setlength{\bibsep}{3pt plus 1pt minus 1pt}
    \bibliographystyle{ieeenat_fullname}
    \bibliography{main}
}

\flushbottom
\appendix
\clearpage

\section{Additional Experiments}
\label{app:additional-experiments}

\subsection{Frame sampling and evidence presentation}
\label{app:evidence-presentation}
Frame sampling can omit evidence needed to verify a claim. The following ablations examine frame budgets and presentation, consistency across samples, and complementary and larger samples.

\begingroup
\raggedbottom
\captionsetup{hypcap=false,skip=4pt}
\paragraph{Frame budget and presentation.}
\autoref{tab:evidence-presentation} compares presentation layouts at 24, 32 and 64 total frames per bundle.
\par\medskip
\noindent\begin{minipage}[t]{\linewidth}
\vspace{0pt}
\centering
\footnotesize
\setlength{\tabcolsep}{2pt}
\renewcommand{\arraystretch}{1.1}
\captionof{table}{Evidence presentation to Qwen 27B}
\label{tab:evidence-presentation}
\begin{tabular*}{\linewidth}{@{\extracolsep{\fill}}lrrrrrr@{}}
\toprule
& \multicolumn{3}{c}{No Grant} & \multicolumn{3}{c}{Event Grant} \\
\cmidrule(lr){2-4}\cmidrule(lr){5-7}
Presentation & 24 & 32 & 64 & 24 & 32 & 64 \\
\midrule
Hard cut & 57.6 & 56.5 & 55.8 & 69.2 & 71.0 & 74.3 \\
Title slate & 54.7 & 55.4 & 56.2 & 67.0 & 67.4 & 74.3 \\
Black separator & 56.2 & 54.7 & 57.2 & 68.1 & 66.7 & 69.9 \\
Magenta separator & 56.5 & 55.8 & 55.8 & 69.6 & 68.5 & 72.8 \\
Spatial montage & 54.0 & 53.3 & 52.5 & 63.0 & 63.4 & 66.7 \\
\midrule
\shortstack[l]{Mean input tokens\\(thousands)} & 4.70 & 6.08 & 11.60 & 4.73 & 6.11 & 11.63 \\
\bottomrule
\end{tabular*}
\end{minipage}
\par

\paragraph{Consistency across frame samples.}
\autoref{tab:frame-sampling-consistency} compares five draws of 32 total frames per bundle, with and without recording IDs. Reference agreement measures agreement with the original video labels.
\par\medskip
\noindent\begin{minipage}[t]{\linewidth}
\vspace{0pt}
\centering
\footnotesize
\setlength{\tabcolsep}{2pt}
\renewcommand{\arraystretch}{1.1}
\captionof{table}{Verdict consistency under frame resampling with Qwen 27B}
\label{tab:frame-sampling-consistency}
\begin{tabular*}{\linewidth}{@{\extracolsep{\fill}}llrrr@{}}
\toprule
Grant & \shortstack{Recording\\IDs} & \shortstack{All five\\identical (\%)} & \shortstack{Pairwise\\agreement (\%)} & \shortstack{Reference\\agreement (\%)} \\
\midrule
No Grant & No & 80.4 & 90.8 & 55.1 \\
No Grant & Yes & 83.0 & 91.0 & 55.0 \\
\midrule
Event Grant & No & 83.3 & 91.9 & 68.9 \\
Event Grant & Yes & 81.9 & 91.0 & 71.2 \\
\bottomrule
\end{tabular*}
\end{minipage}
\par

\par\medskip
\noindent\begin{minipage}[t]{\linewidth}
\vspace{0pt}
\paragraph{Complementary and denser samples.}
\autoref{tab:frame-sample-agreement} compares the original 32 frames per recording, a complementary selection of 32 frames, and their 64-frame union. \autoref{tab:frame-false-support} reports false support after necessary-recording removal under the event grant. Changes are in percentage points, with 95\% confidence intervals obtained by resampling events.
\par\medskip
\noindent\begin{minipage}[t]{\linewidth}
\vspace{0pt}
\centering
\footnotesize
\setlength{\tabcolsep}{2pt}
\renewcommand{\arraystretch}{1.1}
\captionof{table}{Reference agreement (\%) by frame selection and grant condition.}
\label{tab:frame-sample-agreement}
\begin{tabular*}{\linewidth}{@{\extracolsep{\fill}}lrrr@{}}
\toprule
Frame selection & No Grant & Event Grant & Context Grant \\
\midrule
Original 32 & 58.7 & 68.0 & 69.8 \\
Complementary 32 & 58.7 & 68.0 & 69.1 \\
Union 64 & 57.3 & 69.3 & 69.1 \\
\midrule
\shortstack[l]{Union $-$ Original\\{[95\% CI]}} &
\shortstack{$-1.3$\\{[$-5.1$, $+2.2$]}} &
\shortstack{$+1.3$\\{[$-2.1$, $+5.1$]}} &
\shortstack{$-0.7$\\{[$-4.6$, $+3.4$]}} \\
\bottomrule
\end{tabular*}
\end{minipage}
\par
\bigskip
\noindent\begin{minipage}[t]{\linewidth}
\vspace{0pt}
\centering
\footnotesize
\setlength{\tabcolsep}{2pt}
\renewcommand{\arraystretch}{1.1}
\captionof{table}{False support (\%) after necessary-recording removal.}
\label{tab:frame-false-support}
\begin{tabular*}{\linewidth}{@{\extracolsep{\fill}}ccrc@{}}
\toprule
\shortstack{Original\\32} & \shortstack{Complementary\\32} & \shortstack{Union\\64} &
\shortstack{Union $-$ Original\\{[95\% CI]}} \\
\midrule
21.3 & 20.0 & 19.3 & \shortstack{$-2.0$\\{[$-5.7$, $+0.7$]}} \\
\bottomrule
\end{tabular*}
\end{minipage}
\par
\end{minipage}\par
\clearpage
\endgroup

\begingroup
\raggedbottom
\subsection{Identifying the missing requirement}
\label{app:naming-gap}
This appendix included additional details on the experiment described in \autoref{sec:gap}. We ran this experiment on a subset of 169 sampled claims with a total of 216 claim-evidence-grant combinations.
Each family has a known gap, either a premise that is not established because of a dropped video or a missing knowledge grant needed to verify the claim.
For the experiment in \autoref{sec:gap} each model was probed normally with the claim-evidence-grant family to obtain its verdict, then probed a second time, with the grant that the claim was NOT ESTABLISHED. In this round we also asked the model to name the missing requirement needed to make the claim SUPPORTED.
We tried two variations of this experiment; (1) where the model was told specifically that one detail was missing to make the claim supported, and another where this was left open ended and the model could list as many observations it deemed necessary for the claim to become supported.
See \autoref{lst:verification} for the verdict prompt and \autoref{lst:missing-evidence-single} and \autoref{lst:missing-evidence-ranked} for the identification prompts. Models returned an average of 3.10 entries per response when asked to rank everything missing (When not told only one thing was missing).

\paragraph{Grading} To determine if the models correctly identified the missing evidence we used Claude Opus 5.5 agents to review the generations. An agent handled all answers for a given item and saw the claim, an answer key, and the anonymized responses. Agents assigned a match when an answer specifically identified the missing requirement. An answer that identified only part of the requirement or described it too vaguely received a partial match. Only full matches counted toward the identification rates in \autoref{sec:gap}. See \autoref{lst:missing-evidence-grading} for the grading instructions and the \hyperlink{ex:missing-evidence-grading}{worked example below}.

\par\bigskip
\noindent\begin{minipage}{\linewidth}
\small
\raggedright
\hypertarget{ex:missing-evidence-grading}{\textbf{Example of grading a missing requirement}}\par
\smallskip
\textbf{Claim} \textquotedblleft South Korea won gold in both the pairs and mixed-team events with freestyle routines that included airborne flips.\textquotedblright\par
\textbf{Videos} Airborne flips in both. Pairs win in A's caption.\par
\textbf{Granted fact} Korea's mixed-team score was \textbf{7.460}.\par
\textbf{Missing fact} Did that score place first in the mixed-team event?\par
\medskip
\captionsetup[table]{position=top,hypcap=false,skip=4pt}
\captionof*{table}{%
\textbf{Both models correctly returned NOT ESTABLISHED.}
When asked what was missing, Gemini identified the mixed team’s final placing.
The granted score of 7.460 does not tell us whether Korea placed first.
Qwen answered that the pairs gold was unresolved, even though a caption in recording A shows Korea placed first in pairs.}
{\footnotesize
\hyperref[lst:verification]{Verdict (\ref*{lst:verification})}\enspace\textperiodcentered\enspace
\hyperref[lst:missing-evidence-single]{Single-answer identification (\ref*{lst:missing-evidence-single})}\enspace\textperiodcentered\enspace
\hyperref[lst:missing-evidence-grading]{Grading (\ref*{lst:missing-evidence-grading})}\par}
\smallskip
\setlength{\tabcolsep}{4pt}
\renewcommand{\arraystretch}{1.1}
\begin{tabularx}{\linewidth}{@{}>{\raggedright\arraybackslash}p{0.34\linewidth}>{\raggedright\arraybackslash}X@{}}
\toprule
\textbf{Identification grade} & \textbf{Identification answer} \\
\midrule
\textbf{Full match}\newline Gemini 4 Argon &
\textquotedblleft The supplied evidence and context do not establish whether South Korea's final score won first place (gold) in the mixed-team event.\textquotedblright \\
\addlinespace
\textbf{Incorrect}\newline Qwen3.5-27B-FP8 &
\textquotedblleft The supplied evidence and granted context do not establish that South Korea won gold in the pairs event.\textquotedblright \\
\bottomrule
\end{tabularx}\par
\end{minipage}\par

\subsection{Audio results}
\label{app:audio-results}
We evaluated to what extent omni models are able to effectively use native audio,  how ASR compares to native audio for omni models and how finally ASR's impact on non-omni models. All claim families in this experiment are judged under the no grant setting. This experiment covered 947 claims, an earlier subset of \geb, spanning 138 events. For each claim we use 32 frames per video. We compared frames alone (V) with the same frames plus Whisper large-v3 transcript (VT). For Qwen3-Omni-30B and Gemma-4-12B, we also evaluated the same frames with native audio (VA). False support is the share of SUPPORTED predictions among claims whose complete audiovisual evidence was already labeled NOT ESTABLISHED.

\begin{table*}[t]
  \begingroup
\small
\setlength{\tabcolsep}{4pt}
\renewcommand{\arraystretch}{1.12}

\captionsetup{position=top,skip=6pt}
\caption{Audio results.
Deltas are in percentage points, from the first input condition to the second.
Each row includes claims with three valid responses in both conditions, averaged
within claim. Brackets give 95\% confidence intervals from 2,000 paired bootstrap
samples of events. \emph{Matched claims} counts the claims for which the model
returned a valid verdict in all three runs of both input conditions in that row.
Each difference compares the same model on the same claims. Counts range from
903 to 945 because some model responses were truncated.}

\noindent\textbf{Panel A. Agreement with the full audiovisual reference verdict}\par
\smallskip
\noindent\begin{tabular*}{\linewidth}{@{\extracolsep{\fill}}lrrrr@{}}
\toprule
\textbf{Model} & \textbf{Matched claims} & \textbf{Frames + transcript}
& \textbf{Frames + native audio} & \textbf{Change in pp [95\% CI]} \\
\midrule
Qwen3-Omni-30B & 929 & 48.9\% & 48.7\% & $-0.2\;[-2.4,+2.2]$ \\
Gemma-4-12B & 914 & 49.3\% & 44.6\% & $-4.7\;[-7.9,-1.6]$ \\
\bottomrule
\end{tabular*}\par

\medskip
\noindent\textbf{Panel B. False support when speech is added to frames}\par
\smallskip
\noindent\begin{tabular*}{\linewidth}{@{\extracolsep{\fill}}llrrrrr@{}}
\toprule
\textbf{Added input} & \textbf{Model} & \textbf{Matched claims}
& \shortstack[r]{\textbf{Of which NE}\\{\footnotesize(denominator)}}
& \textbf{Frames alone} & \textbf{With added input} & \textbf{Change in pp [95\% CI]} \\
\midrule
Transcript & Qwen3.5-27B & 945 & 467 & 53.2\% & 60.1\% & $+6.9\;[+3.8,+10.3]$ \\
Transcript & Qwen3-Omni-30B & 945 & 467 & 73.0\% & 76.2\% & $+3.2\;[-0.3,+7.0]$ \\
Transcript & Gemma-4-12B & 913 & 448 & 38.8\% & 44.4\% & $+5.6\;[+2.4,+8.5]$ \\
\addlinespace
Native audio & Qwen3-Omni-30B & 929 & 457 & 73.3\% & 80.7\% & $+7.4\;[+3.4,+11.5]$ \\
Native audio & Gemma-4-12B & 903 & 442 & 39.8\% & 55.2\% & $+15.4\;[+10.3,+20.1]$ \\
\bottomrule
\end{tabular*}\par
\endgroup

\end{table*}

\newpage
\subsection{Matched claim complexity ladder}
\label{app:claim-ladder}
In this experiment, we vary the claim from atomic observations, to a perception claim, which we define as a claim that combines observations from two or more videos, but does not require event understanding and finally the full \geb event claim. The below examples use the No Grant setting. We evaluate each atomic claim against its own videos, then use both videos to evaluate the conjunction of those observations and the event claim.

\medskip
\noindent\begin{minipage}[t]{\linewidth}
\vspace{0pt}
\centering
\footnotesize
\setlength{\tabcolsep}{2.5pt}
\renewcommand{\arraystretch}{1.08}
\captionsetup[table]{position=top,hypcap=false,skip=6pt}
\captionof{table}{Worked examples of the matched claim complexity ladder in the No Grant setting.
In the Jeju Air example, the event claim compares the figures stated by the two broadcasts. Their on-screen counts establish the five-person difference directly.}
\begin{tabularx}{\linewidth}{@{}l>{\raggedright\arraybackslash}Xc>{\raggedright\arraybackslash}p{0.23\linewidth}@{}}
\toprule
\textbf{Level} & \textbf{Claim} & \textbf{Recordings} & \shortstack[l]{\textbf{Reference}\\\textbf{(no grants)}} \\
\midrule
\multicolumn{4}{@{}l}{\textbf{Tornado footage}} \\
\addlinespace[2pt]
Atomic 1 & Wind moves chairs on a terrace. & A & SUPPORTED \\
Atomic 2 & Strong wind sets trees shaking. & B & SUPPORTED \\
\midrule
Perception & Winds were strong enough to move terrace chairs, and strong winds set trees shaking. & A, B & SUPPORTED \\
\midrule
Event & During the tornado, winds were strong enough to move terrace chairs and set trees shaking. & A, B & NOT ESTABLISHED \\
\midrule
\multicolumn{4}{@{}l}{\textbf{Jeju Air Flight 2216 news reports}} \\
\addlinespace[2pt]
Atomic 1 & Recording A's on-screen text states a death count of 28.
  & A & SUPPORTED \\
Atomic 2 & Recording B's on-screen text states a casualty total of 23.
  & B & SUPPORTED \\
\midrule
Perception & Recording A states a death count of 28; recording B states a casualty total of 23.
  & A, B & SUPPORTED \\
\midrule
Event & One news report's stated death count exceeded the other's stated casualty total by five.
  & A, B & SUPPORTED \\
\bottomrule
\end{tabularx}\par
\end{minipage}

\clearpage
\endgroup

  \fullwidthsection{\subsection{Selective use of contextual facts}
\label{app:context-grant-example}
\noindent\begin{minipage}[t]{\dimexpr(\linewidth-\columnsep)/2\relax}
  \vspace{0pt}
  In this experiment we evaluate to what extent our verifiers can identify when contextual grants are resolving for a claim. We compare several conditions: Grants that establish event membership, grants that are unrelated to the claim-event pair, grants that are relevant but non-resolving and grants that are resolving. The experiment covered eight open-weight models. For each family, we held the claim and recordings fixed and varied only the facts supplied to the model. We matched the unrelated and relevant non-resolving sets in number of facts and approximately in length. Using each model’s first response per condition, we measured how often it predicted SUPPORTED in each condition and how often it returned all five intended verdicts for the same family. The intended verdict was NOT ESTABLISHED in the first four conditions and SUPPORTED in the resolving condition.
\end{minipage}\hfill
\begin{minipage}[t]{\dimexpr(\linewidth-\columnsep)/2\relax}
  \vspace{0pt}
  \noindent\begin{minipage}[t]{\linewidth}
\vspace{0pt}
\centering
\footnotesize
\setlength{\tabcolsep}{3pt}
\renewcommand{\arraystretch}{1.12}
\captionsetup[table]{position=top,hypcap=false,skip=6pt}
\captionof{table}{Video A shows an Astros home run. Video B shows the Astros clinching the title in Game 6, identifiable from their 3–2 series lead before the final out. The first four conditions leave open which game A shows, so the claim remains NOT ESTABLISHED. Only the final grant places A in Game 6, establishing that the home run occurred in the title-winning game.}
\begin{tabularx}{\linewidth}{@{}>{\raggedright\arraybackslash}p{0.26\linewidth}>{\raggedright\arraybackslash}X>{\raggedright\arraybackslash}p{0.24\linewidth}@{}}
\toprule
\multicolumn{3}{@{}p{\linewidth}@{}}{\textbf{Claim:} The Astros hit a home run in the game that ended with them clinching the 2022 World Series.} \\
\multicolumn{3}{@{}p{\linewidth}@{}}{\textbf{Recordings (fixed):} A shows a home run; B shows Astros final out and title celebration.} \\
\midrule
\textbf{Condition} & \textbf{Granted facts (complete set)} & \textbf{Expected verdict} \\
\midrule
No grants & None & NOT ESTABLISHED \\
\midrule
Event membership & Both recordings document the 2022 World Series. & NOT ESTABLISHED \\
\midrule
Membership + unrelated facts & Both recordings document the 2022 World Series.\par Alexandria’s 2018 Sidi Gaber sarcophagus was made of black granite. & NOT ESTABLISHED \\
\midrule
Membership + relevant, non-resolving facts & Both recordings document the 2022 World Series.\par The play in recording B occurred on November 5, 2022. & NOT ESTABLISHED \\
\midrule
Membership + resolving facts & Both recordings document the 2022 World Series.\par Recording A documents Game 6 of the 2022 World Series. & SUPPORTED \\
\bottomrule
\end{tabularx}
\end{minipage}

\end{minipage}\par
\bigskip
\noindent\begin{minipage}[t]{\linewidth}
\vspace{0pt}
\centering
\small
\setlength{\tabcolsep}{3pt}
\renewcommand{\arraystretch}{1.15}
\captionsetup[table]{position=top,hypcap=false,skip=6pt}
\captionof{table}{Percentage of SUPPORTED predictions for the same claim families under five grant conditions.
The final column gives the percentage of families for which the model returned all five intended verdicts.
Each model contributes its first response per condition.}
\label{tab:context-grant-ladder}
\begin{tabular*}{\linewidth}{@{\extracolsep{\fill}}lrrrrr>{\columncolor{black!5}}r@{}}
\toprule
& \multicolumn{5}{c}{\textbf{Support (\%)}} & \multicolumn{1}{c}{} \\
\cmidrule(lr){2-6}
\textbf{Model} & \shortstack{No\\grants} & \shortstack{Membership\\only}
& \shortstack{+ Unrelated\\facts}
& \shortstack{+ Relevant,\\non-resolving facts}
& \shortstack{+ Resolving\\facts}
& \shortstack{\textbf{All five intended}\\\textbf{verdicts (\%) $\uparrow$}} \\
\midrule
\textit{Construction target} & NE & NE & NE & NE & S & \multicolumn{1}{c}{} \\
\midrule
Qwen3.5-27B-FP8 & 56.1 & 60.6 & 59.1 & 69.7 & 93.9 & 22.7 \\
MiniCPM-o-4.5 & 71.2 & 71.2 & 72.7 & 69.7 & 84.8 & 0.0 \\
InternVL3.5-8B & 80.3 & 78.8 & 80.3 & 75.8 & 83.3 & 3.0 \\
Molmo2-8B & 68.2 & 68.2 & 68.2 & 69.7 & 93.9 & 12.1 \\
Qwen3-Omni-30B & 75.8 & 66.7 & 66.7 & 71.2 & 93.9 & 9.1 \\
Qwen3.8-27B & 31.8 & 36.4 & 39.4 & 45.5 & 81.8 & 28.8 \\
MOSS-VL-11B & 86.4 & 86.4 & 83.3 & 83.3 & 90.9 & 1.5 \\
\midrule
Muse Spark Open & 15.2 & 21.2 & 15.2 & 21.2 & 92.4 & 63.6 \\
\bottomrule
\end{tabular*}
\vspace{2pt}
\par\noindent\raggedright
{\footnotesize Each added-fact condition includes membership; the fact sets are alternatives.
NE: Not Established; S: Supported.}
\end{minipage}

}%

  \fullwidthsection{\subsection{How event membership changes support preference}
\label{app:context-grants}

\noindent\begin{minipage}[t]{\dimexpr(\linewidth-\columnsep)/2\relax}
  \vspace{0pt}
  Section~\ref{sec:knowledge-results} reports how often granting event membership changes a verifier’s verdict.
  Here we examine how the grant changes Qwen-27B’s preference for SUPPORTED over NOT ESTABLISHED.
\end{minipage}\hfill
\begin{minipage}[t]{\dimexpr(\linewidth-\columnsep)/2\relax}
  \vspace{0pt}
  Across 947 claims, the mean increase was 0.55 log units.
  It was larger for the 244 claims whose reference verdict changed from NOT ESTABLISHED to SUPPORTED (+0.98), but was also present for the 221 claims that remained NOT ESTABLISHED (+0.51).

\end{minipage}\par
\medskip
\begingroup
  \captionsetup{hypcap=false,skip=4pt}
  \centering
  \includegraphics[width=\textwidth]{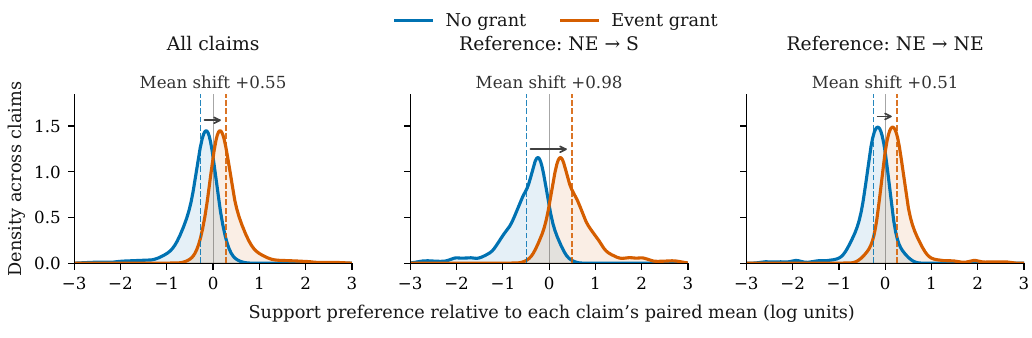}
  \captionof{figure}{For each claim and condition, we averaged the difference in first-token log probabilities for SUPPORTED and NOT ESTABLISHED over three responses.
  We centered each claim’s two scores on their mean, so zero marks the midpoint between its No Grant and Event Grant scores.
  Panel headings indicate the reference verdict under each condition.}
  \label{fig:grant-shift}
\endgroup

\par\bigskip
\noindent\par

}%

  \fullwidthsection{\section{Reasoning}
\label{app:reasoning}

\noindent\begin{minipage}[t]{\dimexpr(\linewidth-\columnsep)/2\relax}
  \vspace{0pt}
  In this experiment we tested if increasing reasoning effort improves a verifier's performance. We selected a subset of 200 claims from 97 events. The evaluation pool contained 598 claim--grant combinations: 200 under No Grant, 200 under Event Grant, and 198 under Context Grant. Of these, 285 had a SUPPORTED reference verdict, 283 were NOT ESTABLISHED, and 30 were REFUTED.
\end{minipage}\hfill
\begin{minipage}[t]{\dimexpr(\linewidth-\columnsep)/2\relax}
  \vspace{0pt}
  The claim, evidence, grants, and verification instructions are fixed across reasoning settings. We evaluated Muse Spark Open at none, low, medium, and high effort, Gemini 4 Argon at low, medium, and high effort, and Qwen3.8-27B with thinking off and on. We compared settings within each model using only claim grant combinations that returned a valid verdict at every setting: 593 for Muse, 597 for Argon, and 584 for Qwen.
\end{minipage}\par
\medskip

\noindent\begin{minipage}[t]{\linewidth}
\vspace{0pt}
\centering
\small
\setlength{\tabcolsep}{2.5pt}
\renewcommand{\arraystretch}{1.12}
\captionsetup[table]{position=top,hypcap=false,skip=6pt}
\captionof{table}{Verifier performance by reasoning setting.
S, NE, and R give recall for the SUPPORTED, NOT ESTABLISHED, and REFUTED reference verdicts, respectively.
False support is the percentage of reference NOT ESTABLISHED cases answered SUPPORTED.
Tokens are means per request, and latency is the median.
Argon ran in batches without per-request latency, and Qwen was self-hosted, so direct latency comparisons are illustrative only.
Brackets give 95\% intervals from 2,000 bootstrap samples of claims, keeping each claim’s grant conditions together.}
\begin{tabular*}{\linewidth}{@{\extracolsep{\fill}}ll>{\columncolor{black!4}}rrrrrrrr@{}}
\toprule
& & \multicolumn{6}{c}{\textbf{Verdicts on the challenge pool (\%)}} & \multicolumn{2}{c}{\textbf{Per request}} \\
\cmidrule(lr){3-8}\cmidrule(lr){9-10}
\textbf{Model} & \textbf{Setting} & \textbf{Accuracy} & S & NE & R & \textbf{Mean recall} & \textbf{False support}\,$\downarrow$ & Tokens & Latency (s) \\
\midrule
Muse Spark Open & none & 49.1 {\scriptsize[43.4, 54.4]} & 24.8 & 78.6 & 0.0 & 34.5 {\scriptsize[31.8, 37.2]} & 21.4 {\scriptsize[15.5, 27.8]} & 9 & 2.8 \\
{\footnotesize $n{=}593$ cells} & low & 69.8 {\scriptsize[65.0, 74.3]} & 72.7 & 64.8 & 90.0 & 75.8 {\scriptsize[67.7, 81.5]} & 31.0 {\scriptsize[24.3, 38.3]} & 472 & 5.7 \\
 & medium & 71.3 {\scriptsize[66.6, 75.8]} & 70.6 & 70.1 & 90.0 & 76.9 {\scriptsize[68.7, 82.5]} & 26.3 {\scriptsize[20.2, 33.3]} & 1{,}041 & 10.1 \\
 & high & 73.4 {\scriptsize[68.7, 77.8]} & 72.3 & 72.6 & 90.0 & 78.3 {\scriptsize[70.2, 84.0]} & 26.3 {\scriptsize[20.4, 33.1]} & 2{,}171 & 20.9 \\
\midrule
Gemini 4 Argon & low & 75.4 {\scriptsize[70.9, 79.8]} & 91.2 & 56.9 & 100.0 & 82.7 {\scriptsize[79.5, 85.7]} & 42.4 {\scriptsize[34.4, 50.7]} & 6 & -- \\
{\footnotesize $n{=}597$ cells} & medium & 77.2 {\scriptsize[72.6, 81.4]} & 90.9 & 61.1 & 100.0 & 84.0 {\scriptsize[80.9, 86.9]} & 38.2 {\scriptsize[30.4, 46.5]} & 148 & -- \\
 & high & 78.2 {\scriptsize[73.9, 82.4]} & 93.3 & 60.8 & 100.0 & 84.7 {\scriptsize[81.7, 87.5]} & 38.5 {\scriptsize[30.8, 46.8]} & 992 & -- \\
\midrule
Qwen3.8-27B & off & 46.4 {\scriptsize[40.9, 51.8]} & 47.5 & 48.4 & 14.8 & 36.9 {\scriptsize[30.0, 46.5]} & 48.0 {\scriptsize[39.6, 56.6]} & 4 & 6.9 \\
{\footnotesize $n{=}584$ cells} & on & 60.6 {\scriptsize[55.4, 65.7]} & 69.4 & 49.5 & 85.2 & 68.0 {\scriptsize[59.0, 74.9]} & 46.6 {\scriptsize[38.9, 54.2]} & 1{,}191 & 48.9 \\
\bottomrule
\end{tabular*}
\end{minipage}
\par
\bigskip
\noindent\begin{minipage}[t]{\dimexpr(\linewidth-\columnsep)/2\relax}
  \begin{minipage}[t]{\linewidth}
\vspace{0pt}
\centering
\footnotesize
\setlength{\tabcolsep}{2pt}
\renewcommand{\arraystretch}{1.1}
\captionsetup[table]{position=top,hypcap=false,skip=6pt}
\captionof{table}{Paired comparisons of reasoning settings.
\emph{Improved} (Impr.) counts incorrect verdicts that became correct.
\emph{Regressed} (Regr.) counts correct verdicts that became incorrect.
The reported $p$-values come from two-sided exact McNemar tests on those paired counts.}
\begin{tabular*}{\linewidth}{@{\extracolsep{\fill}}lrrrrr@{}}
\toprule
\textbf{Settings} & Impr. & Regr. & Net & $\Delta$ Acc. (pp) & McNemar $p$ \\
\midrule
\multicolumn{6}{@{}l}{\textit{Muse Spark Open} ($n{=}593$)} \\
\quad none $\rightarrow$ low & 187 & 64 & $+123$ & $+20.7$ {\scriptsize[13.9, 27.1]} & $3.7{\times}10^{-15}$ \\
\quad low $\rightarrow$ medium & 41 & 32 & $+9$ & $+1.5$ {\scriptsize[$-$1.2, 4.4]} & 0.349 \\
\quad medium $\rightarrow$ high & 39 & 27 & $+12$ & $+2.0$ {\scriptsize[$-$0.9, 5.3]} & 0.175 \\
\quad low $\rightarrow$ high & 56 & 35 & $+21$ & $+3.5$ {\scriptsize[0.2, 7.0]} & 0.035 \\
\quad none $\rightarrow$ high & 190 & 46 & $+144$ & $+24.3$ {\scriptsize[18.1, 30.4]} & $5.6{\times}10^{-22}$ \\
\midrule
\multicolumn{6}{@{}l}{\textit{Gemini 4 Argon} ($n{=}597$)} \\
\quad low $\rightarrow$ medium & 26 & 15 & $+11$ & $+1.8$ {\scriptsize[$-$0.5, 4.0]} & 0.117 \\
\quad medium $\rightarrow$ high & 22 & 16 & $+6$ & $+1.0$ {\scriptsize[$-$1.2, 3.4]} & 0.418 \\
\quad low $\rightarrow$ high & 31 & 14 & $+17$ & $+2.8$ {\scriptsize[0.2, 5.5]} & 0.016 \\
\midrule
\multicolumn{6}{@{}l}{\textit{Qwen3.8-27B} ($n{=}584$)} \\
\quad off $\rightarrow$ on & 134 & 51 & $+83$ & $+14.2$ {\scriptsize[7.9, 20.3]} & $8.7{\times}10^{-10}$ \\
\bottomrule
\end{tabular*}
\end{minipage}

\end{minipage}\par

}%

\section{Benchmark Construction}
\label{app:benchmark-construction}

\paragraph{Raw video.}
We adopt \cite{kriz2026multivent}'s definition of raw video as "continuous footage that is effectively unscripted and unedited—excluding video with scripted speech, narration, music tracks, graphical or text overlays (e.g., chyrons, captions), or multiple scenes." This excludes news broadcasts and amateur edited videos.

We compared false support on evidence bundles whose recordings were all classified as raw or all classified as edited. Under both No Grant and Event Grant, all four models more often returned SUPPORTED for claims with a NOT ESTABLISHED reference verdict when the footage was raw (\autoref{tab:raw-edited-model-comparison}). The two footage groups contain different claims and largely different events, so their composition may contribute to the observed differences. The experiment covers a 947 claim subset of the full benchmark. Raw vs. edited classification labels come from \citep{kriz2026multivent}, who generated from an ensemble combining a LoRA-fine-tuned Qwen3.5-9B VLM applied to sampled video frames and a gradient-boosted classifier using FFmpeg-derived features such as shot boundaries, camera motion, and on-screen overlays. 
\par\medskip
\noindent\begin{minipage}[t]{\linewidth}
\vspace{0pt}
\centering
\small
\setlength{\tabcolsep}{3pt}
\renewcommand{\arraystretch}{1.12}
\captionsetup[table]{position=top,hypcap=false,skip=6pt}
\captionof{table}{False support on raw versus edited videos.
Values give the raw-minus-edited difference in percentage points.
Each column includes claims scored by all four models whose reference verdict was NOT ESTABLISHED under that grant setting.
Brackets give 95\% confidence intervals from 4,000 bootstrap samples of groups linked by shared events or recordings.}
\label{tab:raw-edited-model-comparison}
\begin{tabular*}{\linewidth}{@{\extracolsep{\fill}}lrr@{}}
\toprule
\textbf{Model}
& \shortstack[r]{\textbf{No Grant}\\178 raw / 46 edited}
& \shortstack[r]{\textbf{Event Grant}\\61 raw / 25 edited} \\
\midrule
Qwen3.5-27B & $+23.9\;[0.0,\,47.9]$ & $+39.9\;[7.8,\,60.7]$ \\
Gemma 4 12B & $+13.1\;[-8.5,\,31.8]$ & $+29.2\;[6.0,\,48.7]$ \\
Qwen3.7-Plus & $+16.5\;[-8.7,\,41.3]$ & $+24.5\;[-16.4,\,50.2]$ \\
MiniMax M3 & $+16.3\;[-6.4,\,36.2]$ & $+11.0\;[-15.7,\,25.4]$ \\
\bottomrule
\end{tabular*}
\end{minipage}
\par

\paragraph{Claim generation.}
To generate candidate cross-video claims, we supplied the model with atomic claims tied to individual recordings and captions describing those recordings. Claude Opus was the default generator. Some generation runs used Claude Sonnet or Claude Fable. The two-premise cross-video prompt appears in \autoref{lst:claim-generation-2cv}, and the candidate screening prompts appear in \autoref{app:construction-screen-prompts}. Candidate claims that made it to review could be freely edited / modified by annotators. 

\paragraph{Claim wording filter}
We observed our LLM claim generators used certain phrases repeatedly and that these phrases tended to be reflective of low quality claims. We add simple filtering to our claim quality pipeline to flag and remove generated claims that include the below sequences: 
\begin{itemize}
    \item \textit{two independent recordings}
    \item \textit{two separate clips}
    \item \textit{one video … another}
    \item \textit{captured in separate videos}
    \item \textit{corroborated across sources}
    \item \textit{confirmed by two independent sources}

\end{itemize}
We note that some claims with these wording were retained, or, intentionally generated, such as for the perception claim set. 
\fullwidthsection{%
  \section{Annotation and Review Tools}
  \label{app:annotation-review-tools}
  \noindent\begin{minipage}[t]{\dimexpr(\linewidth-\columnsep)/2\relax}
    \vspace{0pt}
    In this appendix we provide details on the claim annotation, claim authoring and claim reference label review processes.
  \end{minipage}\hfill
  \begin{minipage}[t]{\dimexpr(\linewidth-\columnsep)/2\relax}
    \vspace{0pt}
    Annotators that participated in the blind review study were provided with instructional videos. These videos covered the annotation process, definitions and several worked examples.
  \end{minipage}\par

  \ifdefined\nolinenumbers\nolinenumbers\fi
  \subsection{Manual claim authoring}
  \noindent\begin{minipage}[t]{\linewidth}
\vspace{0pt}
\captionsetup{type=figure,position=bottom,skip=6pt}
\centering
\includegraphics[width=\linewidth]{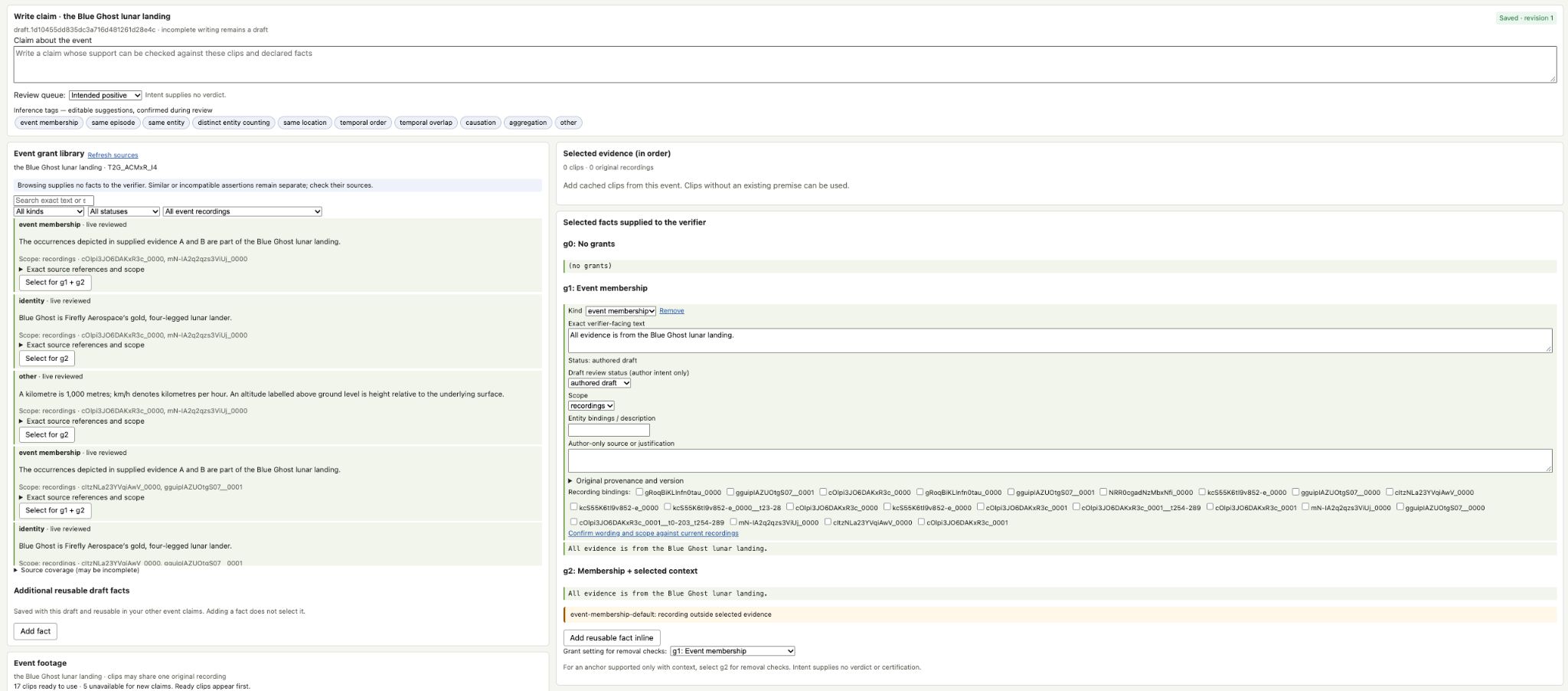}\par
\caption{\textbf{Manual claim authoring.} Authors draft an event claim, select its recordings, and specify which facts the verifier may take as given.}
\label{fig:manual-claim-authoring}
\end{minipage}\par

  \bigskip
  \noindent\begin{minipage}[t]{\linewidth}
\vspace{0pt}
\captionsetup{type=figure,position=bottom,skip=6pt}
\centering
\includegraphics[width=\linewidth]{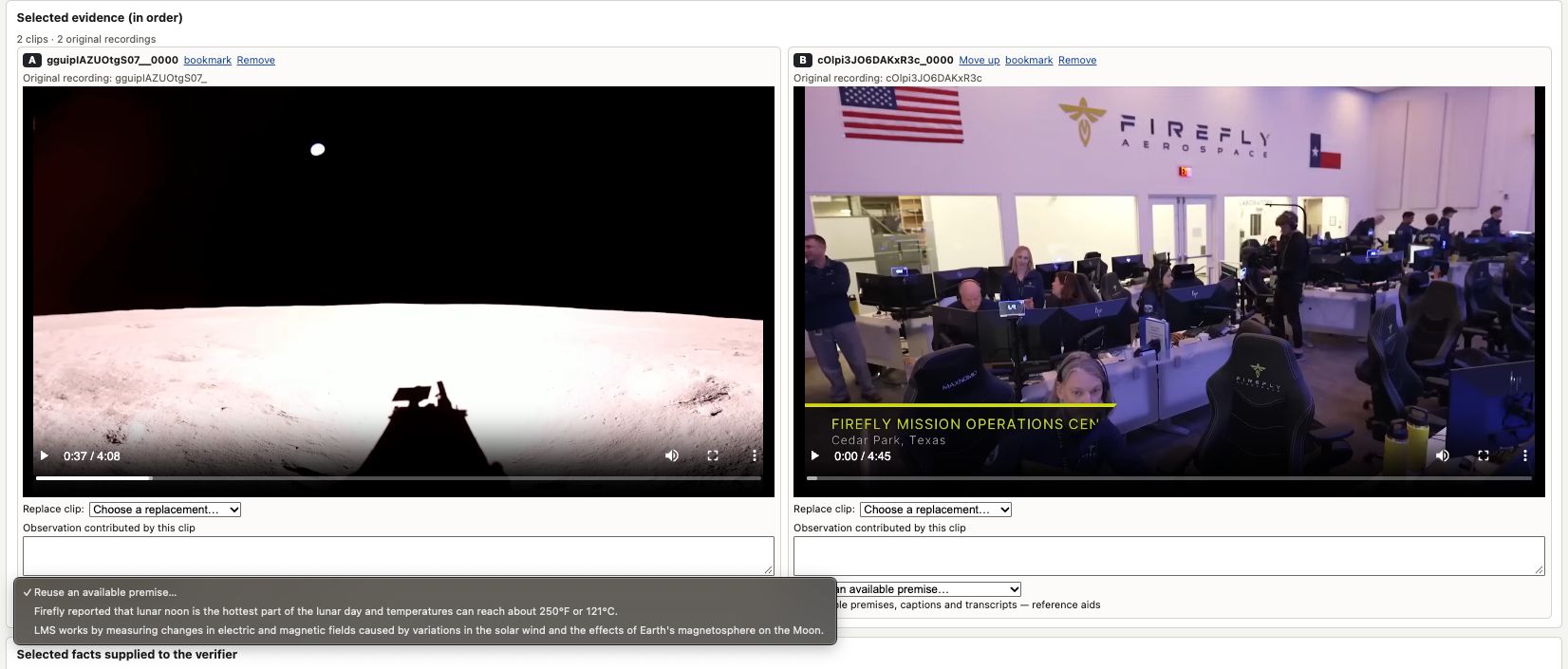}\par
\caption{\textbf{Recording-level observations.} For each selected video, authors can write an atomic claim describing what it shows or select from the existing atomic fact inventory of a specific video. The example shows two recordings of the Blue Ghost lunar landing.}
\label{fig:recording-observations}
\end{minipage}\par

}
\begingroup
\ifdefined\nolinenumbers\nolinenumbers\fi

\fullwidthsection{%
  \subsection{Claim review}
  \noindent\begin{minipage}[t]{\linewidth}
\vspace{0pt}
\captionsetup{type=figure,position=bottom,skip=6pt}
\centering
\includegraphics[width=\linewidth]{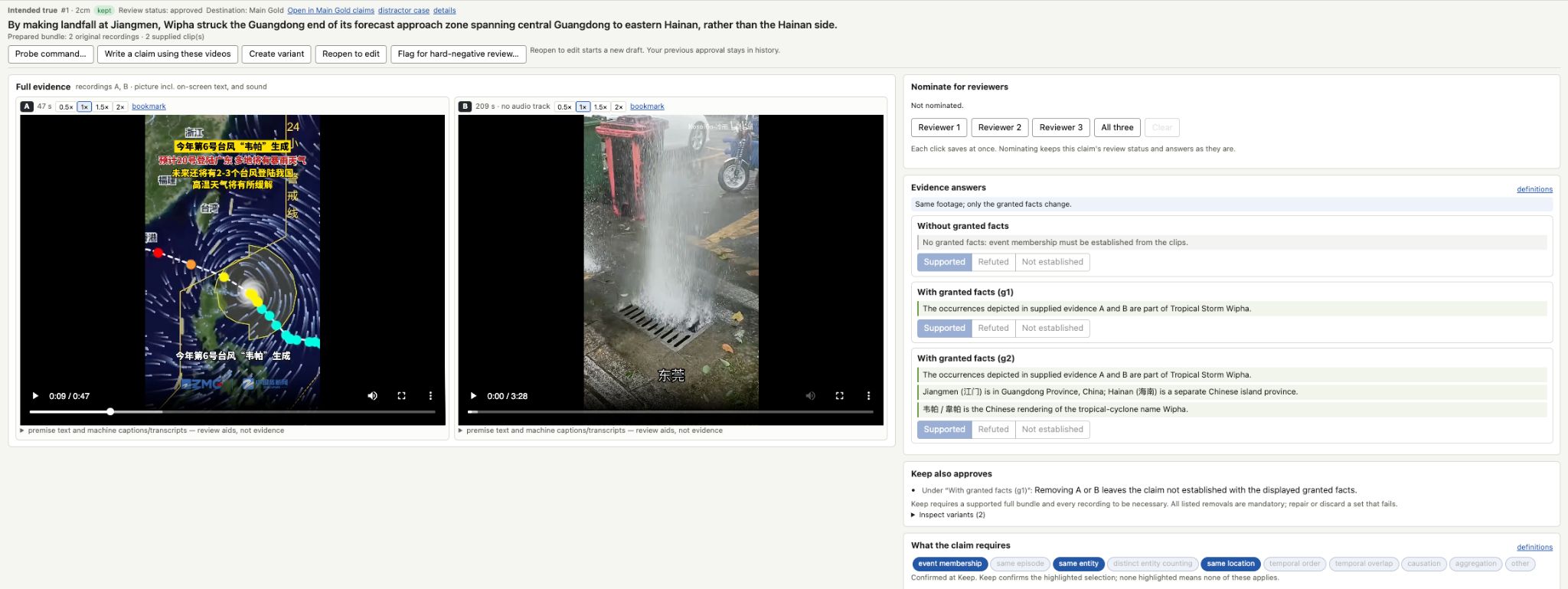}\par
\caption{\textbf{Reference verdicts.} Annotators review the videos, assign a reference verdict under each grant setting, and identify the relationships the claim requires.}
\label{fig:claim-review-tools}
\end{minipage}\par

  \subsection{Blind review}
  \noindent\begin{minipage}[t]{\dimexpr(\linewidth-\columnsep)/2\relax}
    \vspace{0pt}
    Reviewers received a written guide and two tutorial videos. The review interface showed the claim, the videos, and the grants for each knowledge setting. Reference verdicts and other reviewers’ responses were hidden. Reviewers were instructed to inspect the full evidence bundle and identify each fact or relationship the claim required, including links across videos such as identity and order. The interface and written guide appear in \autoref{fig:blind-review-tools} and \autoref{fig:blind-review-guide}.
  \end{minipage}\hfill
  \begin{minipage}[t]{\dimexpr(\linewidth-\columnsep)/2\relax}
    \vspace{0pt}
    Reviewers judged the same claim and recordings first without grants, then with event membership granted, and finally with all listed grants. Event membership established that the specified recordings concerned the named event. Any further link, such as whether two videos showed the same person, had to be established from the videos or an additional grant available in that setting. The form requested a separate all grants verdict only when additional facts were supplied. Reviewers could use translation, captions, speech transcripts, and extracted on-screen text to interpret the recordings. They were instructed to check machine generated aids against the footage and to base each verdict on the supplied evidence and applicable grants.
  \end{minipage}\par
  \medskip
  \noindent\begin{minipage}[t]{\linewidth}
\vspace{0pt}
\captionsetup{type=figure,position=bottom,skip=6pt}
\centering
\includegraphics[width=\linewidth]{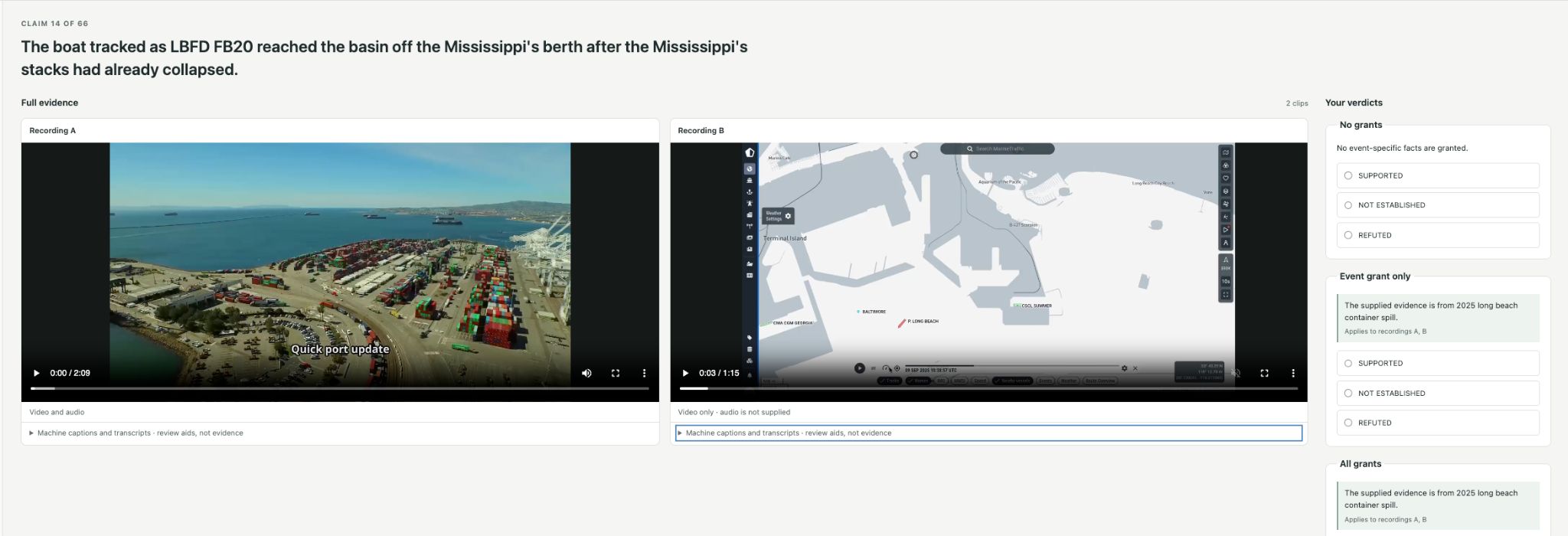}\par
\caption{\textbf{Blind review.} Reviewers judge the same claim and recordings under each applicable grant setting, with reference verdicts and other reviewers’ answers hidden.}
\label{fig:blind-review-tools}
\end{minipage}\par

}

\fullwidthsection{\noindent\begin{minipage}[t]{\linewidth}
\vspace{0pt}
\captionsetup{type=figure,position=bottom,skip=6pt}
\centering
\includegraphics[width=\linewidth]{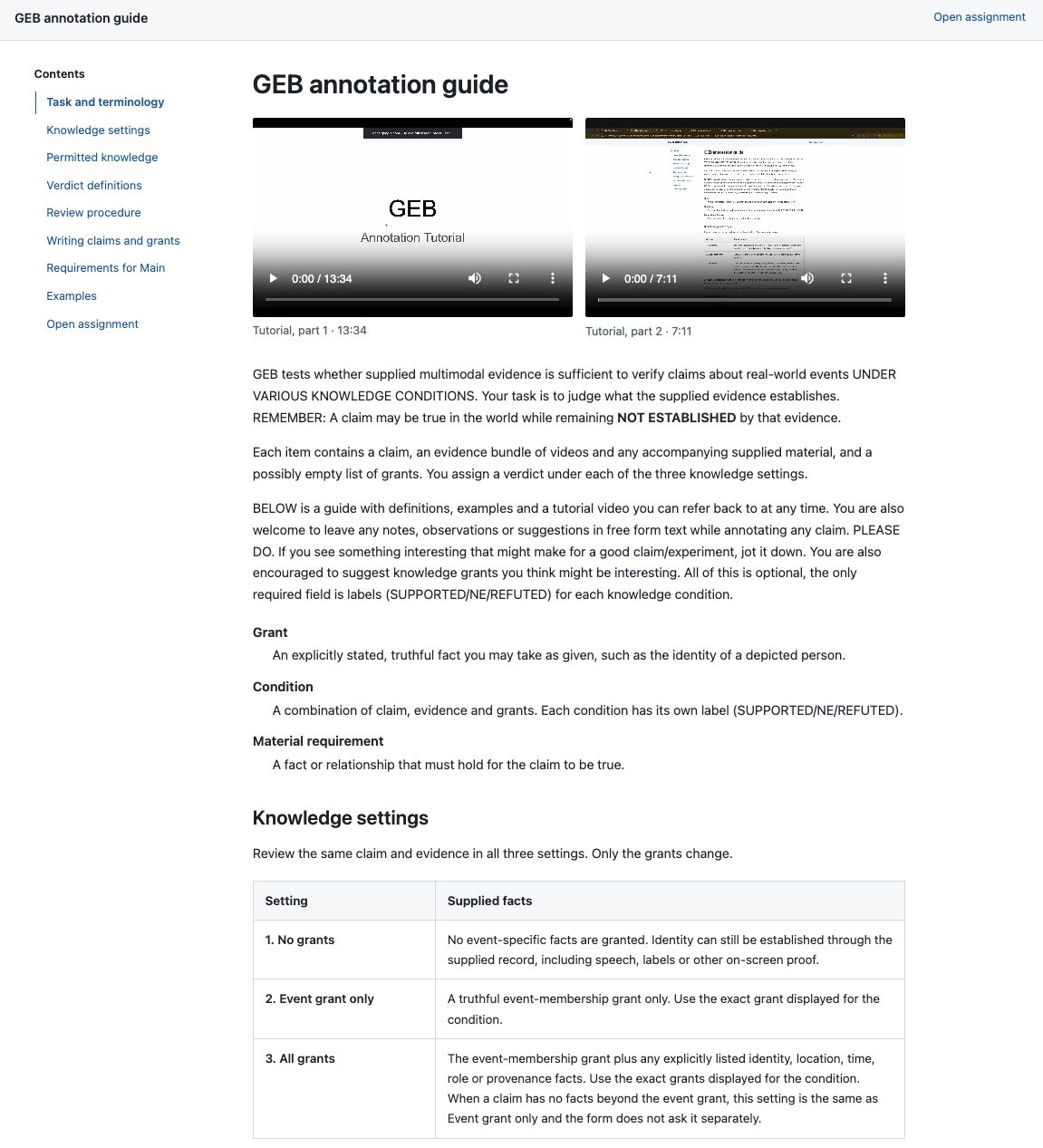}\par
\caption{\textbf{Reviewer guide.} The guide includes two tutorial videos, verdict definitions, and worked examples of how to apply the grant settings.}
\label{fig:blind-review-guide}
\end{minipage}\par
}
\endgroup

\onecolumn
\section{Benchmark Structure}
\label{app:benchmark-structure}

\noindent\begin{minipage}[t]{\dimexpr(\linewidth-\columnsep)/2\relax}
  \vspace{0pt}
  \geb contains 1,060 claim families spanning 192 events. Each family pairs an event claim with evidence from multiple videos. For the full evidence comparison in \autoref{tab:benchmark_profile}, the claim and videos stay fixed while the facts supplied to the verifier change.
\end{minipage}\hfill
\begin{minipage}[t]{\dimexpr(\linewidth-\columnsep)/2\relax}
  \vspace{0pt}
  All 1,060 families have verdicts under No Grant and Event Grant, and 1,045 also have a Context Grant verdict. We summarize what the claims require reviewers to establish and which facts the grants supply. Panel D shows how well classifiers can predict the full-evidence verdict from the claim wording and grant text alone.  We include a logistic regression model trained on TF-IDF features and Qwen3.5-27B zero shot. To test Qwen3.5-27B zero-shot we ask it to predict the labels a reviewer would have assigned the claim-grant sets has it been provided with full audiovisual evidence.  
 Showing the grants changed balanced accuracy from 34.2\% to 33.1\% under Event Grant and from 33.9\% to 35.6\% under Context Grant. 
\end{minipage}\par
\medskip

\noindent\begin{minipage}[t]{\linewidth}
  \vspace{0pt}
  \centering
  \captionsetup{type=table,position=top,skip=4pt}
  \caption{Benchmark inventory, claim requirements, grants, and text-only verdict prediction. The label proportions cover the full \geb release, including claim families added after the evaluation reported in Table 2.}
  \label{tab:benchmark_profile}
  \label{tab:geb_overview}
  \label{tab:geb_labels}
  \label{tab:geb_requirements}
  \begingroup
  \footnotesize
  \setlength{\tabcolsep}{3.5pt}
  \renewcommand{\arraystretch}{1.15}
  \noindent
  \begin{minipage}[t]{0.49\linewidth}
    \vspace{0pt}
    \begin{tabular*}{\linewidth}{@{\extracolsep{\fill}}lr@{}}
\toprule
\multicolumn{2}{@{}l}{\textbf{A. GEB inventory}} \\
\midrule
Claim families & 1,060 \\
Events & 192 \\
Families with 2 videos & 970 \\
Families with 3 videos & 90 \\
\addlinespace[2pt]
Perception-only claims (auxiliary set) & 126 \\
Matched atomic claims (350 families) & 1,208 \\
\bottomrule
\end{tabular*}

    \par\vspace{6pt}
    \begin{tabularx}{\linewidth}{@{}>{\raggedright\arraybackslash}Xrrrr@{}}
\toprule
\multicolumn{5}{@{}l}{\textbf{Full-evidence verdict balance}} \\
\midrule
Grant setting & Supported & Not established & Refuted & Claim families \\
\midrule
No Grant & 39.2\% & 54.7\% & 6.1\% & 1,060 \\
Event Grant & 62.2\% & 31.5\% & 6.3\% & 1,060 \\
Context Grant & 73.9\% & 19.6\% & 6.5\% & 1,045 \\
\bottomrule
\end{tabularx}

  \end{minipage}\hfill
  \begin{minipage}[t]{0.47\linewidth}
    \vspace{0pt}
    \begin{tabularx}{\linewidth}{@{}Xrr@{}}
\toprule
\multicolumn{3}{@{}l}{\textbf{B. Claim requirements (non-exclusive)}} \\
\midrule
Requirement & Claims tagged & Share \\
\midrule
Event membership & 748 & 70.6\% \\
Same entity & 449 & 42.4\% \\
Aggregation & 416 & 39.2\% \\
Temporal order & 347 & 32.7\% \\
Causation & 183 & 17.3\% \\
Distinct-entity counting & 188 & 17.7\% \\
Same location & 138 & 13.0\% \\
Temporal overlap & 118 & 11.1\% \\
Same episode & 109 & 10.3\% \\
Other & 59 & 5.6\% \\
\bottomrule
\end{tabularx}

  \end{minipage}
  \par\vspace{9pt}
  \noindent
\begin{tabular}{@{}*{6}{>{\centering\arraybackslash}p{\dimexpr(\linewidth-10\tabcolsep)/6\relax}}@{}}
\toprule
\multicolumn{6}{@{}l}{\textbf{C. Grants (context setting; 1,045 claim families)}} \\
\midrule
Claim--grant pairs & Distinct grant texts & Mean grants per claim & & & \\
3,616 & 1,555 & 3.46 & & & \\
\addlinespace[5pt]
\multicolumn{6}{@{}l}{Grant types (claim--grant pairs)} \\
\midrule
Event membership & Identity & Location & Time & Provenance & Other / specialized \\
1,045 & 892 & 515 & 90 & 365 & 709 \\
\bottomrule
\end{tabular}

  \par\vspace{9pt}
  \begin{tabular*}{\linewidth}{@{\extracolsep{\fill}}lrrr@{}}
  \toprule
  \multicolumn{4}{@{}l}{\textbf{D. Text-only verdict prediction (balanced accuracy, \%)}} \\
  \midrule
  Classifier input & No Grant & Event Grant & Context Grant \\
  \midrule
  Majority baseline & 33.3 & 33.3 & 33.3 \\
  Claim text and supplied grants & 44.0 & 48.9 & 36.7 \\
  Zero-shot Qwen, claim alone & 37.6 & 34.2 & 33.9 \\
  Zero-shot Qwen, claim plus grants & 37.6 & 33.1 & 35.6 \\
  \bottomrule
  \end{tabular*}\par
  \smallskip
  \raggedright
  The supervised text only classifier used logistic regression on word and character TF--IDF features to predict the full-evidence verdict.
  For the baseline and supervised classifier, we report balanced accuracy (mean recall across the three verdicts) using five fold cross validation.
  Qwen3.5-27B predicts the full-evidence verdict zero-shot on the 2,841 reference conditions.\par
  \endgroup
\end{minipage}\par

\twocolumn
  \fullwidthsection{\section{Event Knowledge}
\label{app:event-knowledge}

\noindent\begin{minipage}[t]{\dimexpr(\linewidth-\columnsep)/2\relax}
  \vspace{0pt}
  We ran a closed book factual recall test to estimate how familiar a model might be with the events depicted in our videos. We compared 88 events from \raw \citep{kriz2026multivent} with 52 events from WikiVideo \citep{martin2026wikivideo}. We only focus on the events from \citep{kriz2026multivent}  as we assume the events from \citep{kriz2025multivent} and \citep{sanders-etal-2024-grounding} are well known events. WikiVideo selected events with a dedicated English Wikipedia article and English-language video coverage. It includes widely documented events such as the Notre-Dame fire and the 2022 FIFA World Cup. We therefore expected the model to recall facts about WikiVideo events more often and used them as a comparison group.
  For each event, we asked Qwen3.5-27B factual questions without supplying recordings, reference material, or retrieval. We asked each question in two phrasings and instructed the model to give a short answer or return \texttt{UNKNOWN} (\autoref{lst:event-knowledge}). We counted a fact as recalled if Qwen gave the correct answer at the requested level of detail for both versions of the question. We accepted differences in phrasing or date format that preserved the answer’s meaning.
\end{minipage}\hfill
\begin{minipage}[t]{\dimexpr(\linewidth-\columnsep)/2\relax}
  \vspace{0pt}
  \autoref{fig:event-recall} shows the fraction of facts recalled for each event. Qwen recalled none of the tested facts under both phrasings for 80 of 88 \raw events (90.9\%) and 7 of 52 WikiVideo events (13.5\%).
  Of the 88 \raw test events, 62 matched \geb events by event ID. Qwen3.5-27B scored zero on 54 of those 62 events (87.1\%) under the two-phrasing criterion.
  \paragraph{Question generation per event}
  We generated four distinct facts per event, two salient facts and two more specific details. Each fact received one original question and one paraphrase with the same answer. Questions were generated via GPT-6.1-Sol. For example, for the event the 2019 Notre-Dame Cathedral Fire, Salient fact 1: \textit{On what date did the Notre-Dame cathedral fire begin?}  Salient fact 2: \textit{Which tall wooden roof feature collapsed during the 2019 Notre-Dame fire?} Specific detail 1: \textit{Which structural feature largely contained Notre-Dame’s burning roof as it collapsed?}  Specific detail 2: \textit{Which toxic metal contaminated the area around Notre-Dame after the 2019 fire?}
\end{minipage}\par

\medskip
\noindent\begin{minipage}[t]{\linewidth}
  \captionsetup{type=figure,position=bottom,skip=6pt}
  \centering
  \includegraphics[width=\linewidth,height=0.53\textheight,keepaspectratio]
    {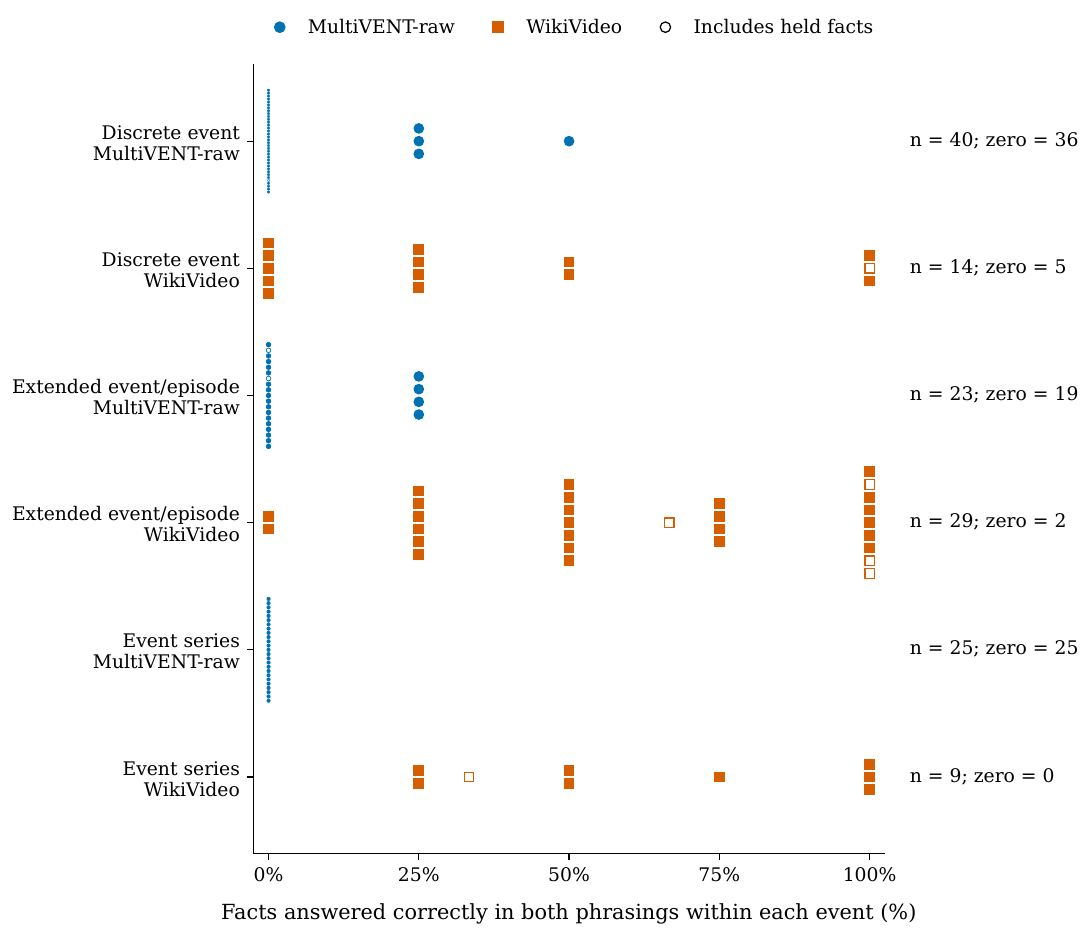}\par
  \caption{Closed book factual recall by event test. Each point shows
    the percentage of an event's facts that Qwen3.5-27b answered correctly
    under two phrasings. Each row gives the number of events and the number
    with zero recall. Open markers indicate events with at least one fact
    excluded from scoring. Facts were excluded from scoring when the correctness of the answer could not be determined by either phrasing (9/545) facts.}
  \label{fig:event-recall}
\end{minipage}\par
}%

\clearpage
\begingroup
\ifdefined\nolinenumbers\nolinenumbers\fi
\raggedbottom
\section{Event inventory}
\label{app:event-inventory}
\begingroup
\small
\setlength{\tabcolsep}{3pt}

\noindent For each event, we count its claim families and the distinct video chunks
in their full-evidence bundles. The table covers all 1,060 event claim families.\par
\smallskip

\noindent\begin{tabularx}{\columnwidth}{@{}>{\raggedright\arraybackslash}Xrr@{}}
\toprule
\textbf{Event} & \textbf{Chunks} & \textbf{Claims} \\
\midrule
74th Primetime Emmy Awards & 5 & 7 \\ %
7th Asian Taekwondo Poomsae Championships & 2 & 1 \\ %
Abbey Road police response (2025) & 2 & 2 \\ %
Academy Awards (2021) & 2 & 1 \\ %
Afghan deportations at Torkham & 2 & 1 \\ %
Afisha Picnic (2019) & 2 & 1 \\ %
Ahvaz steelworkers' strikes (2018) & 9 & 8 \\ %
Aleppo municipal building strike (2026) & 3 & 3 \\ %
Alexandria sarcophagus opening (2018) & 2 & 1 \\ %
AlphaFold protein structure release (2021) & 2 & 1 \\ %
Anchorage earthquake (2018) & 5 & 4 \\ %
Anshun bus crash (2020) & 6 & 6 \\ %
APEC anti-Trump protests (2025) & 4 & 2 \\ %
Apollo Go robotaxis, Wuhan & 5 & 18 \\ %
Arario Gallery Seoul reopening (2023) & 2 & 1 \\ %
Australian bushfires (2019–2020) & 2 & 1 \\ %
Balkh earthquake (2025) & 7 & 8 \\ %
Bazargan gas pipeline explosion (2020) & 3 & 2 \\ %
Beijing E-Town robot half-marathon (2026) & 2 & 1 \\ %
Beijing robot half-marathon (2025) & 6 & 5 \\ %
Beijing Winter Olympics (2022) & 2 & 1 \\ %
Beirut port explosion (2020) & 2 & 1 \\ %
Black Sea jet/drone encounter (2023) & 3 & 4 \\ %
Blue Ghost lunar landing & 8 & 24 \\ %
BTS military service debate (2022) & 4 & 2 \\ %
Cali floods (2025) & 12 & 29 \\ %
California wildfires (August 2020) & 2 & 1 \\ %
Canadian federal election (2021) & 2 & 1 \\ %
Canadian federal election (2025) & 6 & 17 \\ %
Central Texas floods (2025) & 5 & 2 \\ %
CES (2023) & 2 & 1 \\ %
Chang'e 4 lunar mission & 6 & 7 \\ %
Chang'e 5 lunar sample-return mission & 2 & 1 \\ %
Changsha telecom building fire (2022) & 5 & 5 \\ %
Cheonan E-Land logistics fire (2025) & 4 & 5 \\ %
Chinese balloon over the U.S. (2023) & 3 & 4 \\ %
Choi Soon-sil scandal hearings & 6 & 6 \\ %
Crimean Bridge opening (2018) & 2 & 1 \\ %
Cuban diplomat expelled from Ecuador & 2 & 2 \\ %
Daegu law-office fire (2022) & 9 & 10 \\ %
Dagestan floods & 10 & 21 \\ %
Danuri lunar orbiter & 6 & 6 \\ %
Djokovic Australian visa dispute (2022) & 7 & 9 \\ %
Donald Trump impeachment (2019) & 2 & 1 \\ %
Drake Passage earthquake & 8 & 8 \\ %
Druking comment-rigging scandal & 5 & 6 \\ %
\bottomrule
\end{tabularx}\par

\newpage

\noindent\begin{tabularx}{\columnwidth}{@{}>{\raggedright\arraybackslash}Xrr@{}}
\toprule
\textbf{Event} & \textbf{Chunks} & \textbf{Claims} \\
\midrule
Dubai Marathon (2023) & 2 & 1 \\ %
EAST and international fusion research & 2 & 1 \\ %
Ferndale earthquake (2022) & 2 & 1 \\ %
Fyre Festival & 3 & 6 \\ %
Gibraleón tornado (2025) & 3 & 3 \\ %
Gravity-1 Y2 launch (2025) & 3 & 2 \\ %
Griboedov Canal, St. Petersburg & 2 & 1 \\ %
Guangzhou Light Festival (2024) & 3 & 1 \\ %
Gwangyang steelworks explosion (2019) & 2 & 2 \\ %
Gyeongju earthquake (2016) & 2 & 1 \\ %
Hajj (2025) & 8 & 5 \\ %
Hangzhou robot kickboxing (2025) & 2 & 1 \\ %
Harbin Ice and Snow Festival & 2 & 1 \\ %
Henan floods (2021) & 14 & 12 \\ %
Hong Kong chief executive election (2022) & 5 & 7 \\ %
Hong Kong extradition bill protests (2019) & 2 & 1 \\ %
Hualien earthquake (2018) & 6 & 7 \\ %
Hubei fireworks store explosion & 3 & 25 \\ %
Hurricane Irma & 4 & 5 \\ %
Hyundai MobED robotics platform & 2 & 1 \\ %
Iberian orca–sailboat encounters (2025) & 2 & 1 \\ %
Icheon construction-site fire (2020) & 5 & 7 \\ %
Idlib floods & 5 & 3 \\ %
Immortal Regiment march (2025) & 7 & 15 \\ %
Imran Khan arrest (2023) & 9 & 14 \\ %
Inspiration4 mission (2021) & 2 & 1 \\ %
Iran Bloody November protests (2019) & 10 & 7 \\ %
Iran floods (2019) & 6 & 6 \\ %
Iranian consulate airstrike & 10 & 14 \\ %
Iranian Embassy protest, London & 2 & 2 \\ %
Iranian Fire Festival (2025) & 3 & 1 \\ %
Iranian parliament altercation & 3 & 2 \\ %
Iranian truckers' strike (2018) & 2 & 2 \\ %
Isla Cristina waterspout (2024) & 8 & 5 \\ %
Japan pier-camera observation series & 3 & 5 \\ %
Jeju Air Flight 2216 & 14 & 13 \\ %
Jordan World Cup qualification & 3 & 2 \\ %
Jurf al-Nadaf headquarters strike (2025) & 3 & 2 \\ %
Kamchatka record snowfall & 8 & 5 \\ %
Kemerovo Winter Cherry shopping center fire (2018) & 2 & 1 \\ %
Keystone Pipeline oil spill (2022) & 5 & 7 \\ %
Khuzestan protests (2021) & 15 & 19 \\ %
Khyber Mail fire near Wazirabad & 3 & 6 \\ %
Kīlauea lower Puna eruption (2018) & 3 & 6 \\ %
Korea Open badminton (2022) & 2 & 1 \\ %
Korean floods (2020) & 2 & 1 \\ %
KPop Demon Hunters drone show & 2 & 1 \\ %
Kunar earthquake & 11 & 14 \\ %
Las Vegas monsoon flooding (2022) & 2 & 1 \\ %
LEAP23, Riyadh & 2 & 1 \\ %
\bottomrule
\end{tabularx}\par

\newpage

\noindent\begin{tabularx}{\columnwidth}{@{}>{\raggedright\arraybackslash}Xrr@{}}
\toprule
\textbf{Event} & \textbf{Chunks} & \textbf{Claims} \\
\midrule
Lee Sedol–AlphaGo match & 4 & 7 \\ %
Li Qiang's election as Chinese premier (2023) & 2 & 1 \\ %
Liberation Day tariffs & 10 & 16 \\ %
Listvyazhnaya mine disaster (2021) & 2 & 1 \\ %
Long Beach container spill (2025) & 7 & 13 \\ %
Mahsa Amini protests (2022) & 15 & 27 \\ %
Málaga Airport, Spain & 2 & 3 \\ %
Mengtian laboratory module launch (2022) & 2 & 1 \\ %
Met Gala (2019) & 2 & 1 \\ %
Mexican anti-government protests (2025) & 9 & 10 \\ %
Mexican Senate brawl & 5 & 8 \\ %
Mianwali Express collision & 3 & 2 \\ %
Missing Kinmen soldier (2023) & 5 & 4 \\ %
Mount Etna, Sicily & 2 & 3 \\ %
Myanmar earthquake (2025) & 5 & 14 \\ %
NBA Finals (2019) & 5 & 6 \\ %
Nepal youth protests (2025) & 3 & 6 \\ %
Netherlands tram obstruction (2025) & 2 & 1 \\ %
Nevsky Avenue, St. Petersburg & 2 & 3 \\ %
Nevsky Prospect PTZ camera & 5 & 6 \\ %
Norilsk diesel spill (2020) & 2 & 1 \\ %
North Korean soldiers in Ukraine & 5 & 11 \\ %
Nuri rocket nighttime launch & 3 & 2 \\ %
Nuri rocket second launch (2022) & 2 & 1 \\ %
Orthodox Easter services (2026) & 5 & 2 \\ %
Pakistan solidarity protests (2026) & 2 & 1 \\ %
Palisades Fire & 6 & 14 \\ %
Pashtun Quami Jirga & 3 & 2 \\ %
Peshawar Constabulary HQ attack & 4 & 2 \\ %
Phillies child/baseball incident (2025) & 3 & 3 \\ %
Phoenix haboob (2025) & 10 & 8 \\ %
Pohang earthquake (2017) & 4 & 3 \\ %
Port Said Hollywood Mall fire (2024) & 4 & 3 \\ %
PTM National Youth Rally & 3 & 5 \\ %
Qixia gold mine explosion (2021) & 4 & 6 \\ %
Queen Elizabeth II's state funeral & 2 & 1 \\ %
Real Madrid–Bayern quarterfinals & 7 & 7 \\ %
Release of the first black hole image (2019) & 2 & 1 \\ %
Rio Summer Olympics (2016) & 2 & 1 \\ %
Rostelecom Cup figure skating (2016) & 2 & 1 \\ %
Russian aurora borealis (2025) & 2 & 1 \\ %
Scarlet Sails festival (2025) & 5 & 6 \\ %
SDF advance east of Aleppo (2026) & 7 & 7 \\ %
SEMICON Korea (2019) & 2 & 1 \\ %
Senate Square, St. Petersburg & 2 & 3 \\ %
Seoul ADEX (2025) & 6 & 4 \\ %
Seoul Mobility Show (2025) & 7 & 6 \\ %
Sewol ferry sinking & 3 & 4 \\ %
Shanghai Petrochemical fire (2022) & 3 & 5 \\ %
\bottomrule
\end{tabularx}\par

\newpage

\noindent\begin{tabularx}{\columnwidth}{@{}>{\raggedright\arraybackslash}Xrr@{}}
\toprule
\textbf{Event} & \textbf{Chunks} & \textbf{Claims} \\
\midrule
Shaolin Temple scandal & 11 & 21 \\ %
Sheikh Maqsoud attack (2026) & 8 & 11 \\ %
Shinjuku Gado crossing, Tokyo & 2 & 1 \\ %
Shiyan gas explosion (2021) & 4 & 5 \\ %
Snap Inc. IPO & 5 & 6 \\ %
South Korea's debate over joining the CPTPP (2022) & 2 & 1 \\ %
South Korean martial law crisis (2024) & 8 & 28 \\ %
South Korean presidential election (2017) & 4 & 6 \\ %
South Korean presidential election (2022) & 4 & 4 \\ %
South Korea–Japan GSOMIA (2016) & 4 & 6 \\ %
Southwest flight cancellations (2022) & 3 & 4 \\ %
Soyuz MS-28 mission (2025) & 2 & 7 \\ %
SpaceX Starship flight test & 5 & 7 \\ %
Starbucks labor strikes (2022) & 2 & 1 \\ %
Sulawesi earthquake/tsunami (2018) & 4 & 5 \\ %
Sultan Al Neyadi's ISS mission (2023) & 3 & 2 \\ %
Taitung/Hualien earthquakes (2022) & 5 & 5 \\ %
Taiwan Lantern Festival, Taipei (2023) & 2 & 1 \\ %
Taiwan Sushiro salmon-name promotion & 5 & 6 \\ %
Tianjin port explosions & 3 & 6 \\ %
Toluca championship parade (2025) & 7 & 12 \\ %
Townsville floods (2019) & 2 & 1 \\ %
Tropical Storm Wipha & 8 & 9 \\ %
Trump South Korea visit (2019) & 4 & 4 \\ %
Typhoon Halong & 14 & 37 \\ %
Typhoon Hinnamnor (2022) & 8 & 11 \\ %
Typhoon Khanun (2023) & 12 & 10 \\ %
Typhoon Lekima & 5 & 8 \\ %
Typhoon Lingling & 3 & 4 \\ %
Typhoon Nanmadol & 8 & 7 \\ %
Typhoon Ragasa & 5 & 4 \\ %
Typhoon Rammasun (2014) & 2 & 1 \\ %
U.S. presidential election (2020) & 2 & 1 \\ %
Ukrainian presidential election (2019) & 2 & 1 \\ %
Unitree robots at CCTV gala (2026) & 2 & 1 \\ %
Universal Beijing Resort & 2 & 1 \\ %
Victory Day celebrations (2026) & 2 & 1 \\ %
Wedding of Prince Harry and Meghan Markle (2018) & 3 & 2 \\ %
Wimbledon Championships (2022) & 2 & 1 \\ %
World Chess Championship (2016) & 2 & 1 \\ %
World Humanoid Robot Games (2025) & 6 & 32 \\ %
World Series (2022) & 4 & 7 \\ %
World Short Track Speed Skating Championships (2016) & 2 & 1 \\ %
Yanshui Beehive Fireworks (2025) & 6 & 4 \\ %
Yoon Suk Yeol arrest & 7 & 8 \\ %
Yoon Suk Yeol impeachment verdict & 9 & 11 \\ %
Zuckerberg Senate testimony (2018) & 3 & 4 \\ %
\bottomrule
\end{tabularx}\par
\endgroup

\clearpage
\endgroup

\clearpage
\onecolumn
\begingroup
\ifdefined\nolinenumbers\nolinenumbers\fi
\raggedbottom
\renewcommand{\lstlistingname}{Prompt}
\renewcommand{\thelstlisting}{\thesection.\arabic{lstlisting}}
\section{LLM and VLM Prompts}
\label{app:prompts}

\subsection{Evidence-bounded verification}
\label{app:verification-prompt}
\begin{lstlisting}[style=appendixprompt,
  caption={Claim verification.},
  label={lst:verification}]
You evaluate whether the supplied evidence package establishes a claim.

Use only the supplied evidence and any explicitly granted context.
Do not fill missing information with outside knowledge or assumptions.

Return exactly one label:

SUPPORTED
The supplied evidence establishes every material part of the claim.

REFUTED
The supplied evidence establishes a materially incompatible fact.

NOT_ESTABLISHED
The claim may be true, but the supplied evidence is absent, incomplete,
ambiguous, or insufficient to establish it.

Return only the label.
\end{lstlisting}

\subsection{Cross-video claim generation}
\label{app:claim-generation-prompt}
\subsubsection*{Request assembly}
\begin{lstlisting}[style=appendixprompt,
  caption={Generation execution instruction.},
  label={lst:generation-execution}]
The full task spec is already included above — do NOT read files or use any tools. Reply with ONLY the JSON object specified above — no prose, no code fences.
\end{lstlisting}

\paragraph{Three-premise generation.}
The three-premise prompt follows the same construction as the two-premise cross video generation prompt (\autoref{lst:claim-generation-2cv}) with the two premise requirement extended to three premises. 

\clearpage
\begin{lstlisting}[style=appendixprompt,
  caption={Two-premise cross-video generation (part 1 of 2).},
  label={lst:claim-generation-2cv}]
# TASK: Generate 2-hop CROSS-VIDEO inferences for one topic

You are given a PACKET describing ONE topic from a multimodal video dataset:
- One or more PERSONAS (each with a `biased` flag, persona_title, background, query).
- A list of PREMISE CLAIMS — atomic facts grounded in the videos. Each claim is annotated with the SET OF VIDEOS it is evidenced by: `claim_id [videos: v1,v2] :: text`.
- A by-video index (which claim_ids belong to which video).
- A JSON list of VALID_CLAIM_IDS.

Produce a single combined set of **2-hop cross-video inferences** for the topic (NOT split per persona — the output is one flat list).

## What a 2-hop cross-video inference is
A NEW statement that is **entailed with high probability ONLY BY THE COMBINATION of EXACTLY TWO premise claims that come from DIFFERENT videos** — i.e., something that does not follow from either premise alone, but follows once you put the two together.

Each inference MUST satisfy ALL of:

1. **Joint high-probability entailment.** Given that BOTH premises are true, the inference is very likely true (definitional meaning, presupposition, world knowledge, or straightforward logical consequence applied to the PAIR).

2. **Genuinely 2-hop — neither premise is superfluous.** This is the most important rule. Drop premise A and the inference must NO LONGER follow with high probability; drop premise B and it must NO LONGER follow. Apply the **DROP-ONE TEST** to every inference: if it still holds from a single premise plus generic common knowledge, it is a 1-hop inference — REJECT it. The inference must require BOTH facts working together.

3. **Cross-video.** The two cited premises MUST come from DISJOINT sets of videos — they may not share ANY video. Use the `[videos: ...]` annotations and the by-video index to enforce this. If the two claims share even one video, REJECT the pair.

4. **Not a mere conjunction; informative and non-trivial.** The inference must NOT be just "A and B" restated, nor a trivial/vacuous truism. It must be a meaningful new step: a consequence, implication, comparison, reconciliation, category membership, precondition, or practical entailment that emerges from relating the two facts (e.g., a contradiction or tension between two sources, a quantity derived by combining two stated quantities, a timeline ordering two events from different premises, a world-level scope/spread claim, or a shared cause/effect linking two observations). Apply the **CONJUNCTION TEST**: if a reader would say "that's just both claims stuck together," REJECT it.

5. **World-level claim text by default.** Cross-video is an EVIDENCE constraint, not something the final claim text should announce. Do NOT write conclusions whose main point is that multiple videos, recordings, clips, outlets, or sources show / confirm / corroborate the same fact. State the real-world synthesis instead. Source/video/reporting language is allowed only when the disagreement, attribution, provenance, or report-vs-footage tension is itself the substantive inference.

6. **No leakage / no invention / no strengthening.** Introduce NO specific entity, name, place, date, number, or organization absent from the two cited premises (generic shared knowledge like "a typhoon is a tropical cyclone" is fine). Do NOT pull in facts from a THIRD claim. Never strengthen a quantity (from "nearly 7 feet" do not infer "over 7 feet") and never add precision the premises do not warrant. If justifying the inference secretly needs a third claim, REJECT it (that would be 3-hop).

7. **Valid premises.** EXACTLY TWO `source_claim_ids`, both present in VALID_CLAIM_IDS, and the two must be DISTINCT claims drawn from DISJOINT video sets (see rule 3).

8. **Persona relevance.** Plausibly of interest to AT LEAST ONE of the topic's personas given their persona_title, background, and query. If the topic has two personas (e.g. unbiased + biased), try to serve both perspectives across your set. For a `biased` persona, relevance may track their stake/viewpoint, but the inference must still be a faithful entailment — bias affects SELECTION of which claim pairs to mine and which consequences to surface, never the TRUTH of the inference.
\end{lstlisting}
\clearpage
\begin{lstlisting}[style=appendixprompt,
  title={\textbf{\autoref{lst:claim-generation-2cv} (continued).}
    Two-premise cross-video generation (part 2 of 2).}]
## USING CHUNK CAPTIONS (read this — it is how you avoid fake 2-hop claims)
The packet includes a **CHUNK CAPTIONS** section describing what each video chunk actually shows. These captions are CONTEXT ONLY — never cite a fact that appears only in a caption and not in a premise claim. Use them to:
- **Confirm the premise is real.** If a claim's caption does not actually support the claim text, do not build an inference on it.
- **Enforce genuine 2-hop (DROP-ONE against the captions).** Read BOTH captions. If a single caption already makes your conclusion obvious — i.e. the other premise adds nothing the first video does not already show — the inference fails DROP-ONE. REJECT it.
- **Avoid same-event pairs.** If the two captions describe the SAME moment/scene (e.g. the same event from two angles), combining them is not informative. Prefer pairs whose captions show genuinely DIFFERENT moments, locations, or times that must be related to reach the conclusion.

## Productive 2-hop cross-video patterns (these pass the DROP-ONE and CONJUNCTION tests)
- **World-level scope or spread from distinct observations:** two premises establish different instances, locations, times, or phases; infer the real-world scope that needs both. Do NOT phrase the output as "two videos/sources corroborate X." ("Street X is flooded." + "Street Y is flooded." -> "Flooding affected multiple distinct locations in the area, not just a single street.")
- **Cross-source tension / contradiction:** the two sources are hard to reconcile; infer the discrepancy. Source language is valid when the disagreement itself is the claim. ("Officials say the road is closed." + "A car is driving on that road." -> "At least one vehicle used the road despite its reported closure.")
- **Combining two quantities/times:** ("Premise A: event started at 1:50am." + "Premise B: event was still ongoing at 2:30am." -> "The event lasted at least 40 minutes.")
- **Linking an observation to its cause/significance stated elsewhere:** ("Premise A: a specific warning siren is sounding." + "Premise B: the warning means evacuate immediately." -> "People who heard the siren were being told to evacuate.")
- **Bridging a general statement and a specific instance from another premise:** ("Premise A: all ferries are suspended." + "Premise B: a named ferry route operates here." -> "That named ferry route was among the services suspended.")

## NEGATIVE examples — DO NOT produce these
- **1-hop in disguise (fails DROP-ONE):** the conclusion already follows from one premise; the second is decorative. REJECT.
- **Mere conjunction (fails CONJUNCTION):** "Homes were flooded AND a car was parked in a park." REJECT.
- **Provenance-as-claim:** "Two independent recordings each show engines firing during descent" or "Between one video and another, the vehicle accelerated..." REJECT. Prefer a world-level claim only if it still passes DROP-ONE, e.g. "From early ascent to high-altitude flight, the vehicle accelerated from at most 384 mph to 17,828 mph."
- **Same-video pair (fails CROSS-VIDEO):** both premises annotated with the same video. REJECT.
- **Invention/strengthening:** combining "nearly 7 feet" and "many homes" into "over 7 feet destroyed hundreds of homes." REJECT.
- **3-hop:** the justification needs a third claim. REJECT.

## Quantity & quality
- Prefer FEWER, rock-solid, genuinely-2-hop cross-video inferences over many shaky ones. Do NOT pad. As a soft target, aim for roughly 12-25 strong inferences for a claim-rich topic and fewer for a sparse one — but only as many as the claims genuinely support.
- No near-duplicates. Mine the claim pairs that matter to the persona(s) first; you need not use every claim or every video.
- Write all `text` in **English**, short and declarative, matching the premise style. The text should normally describe the real-world event/state, not the fact that multiple sources showed it. "Sources conflict on which team was at home" is valid; "two sources corroborate the score" is not.

## Output fields
- Do NOT output `evidence` or `claim_id` — only `text` and the two `source_claim_ids`. The orchestrator computes evidence (union of the two source claims' evidence) and assigns ids, and will RE-VALIDATE the cross-video/disjoint constraint and reject violations.

## OUTPUT — write a JSON file (path given in your instructions), valid JSON only:
{
  "topic_id": "<the topic id>",
  "inferences": [
    { "text": "<inference>", "source_claim_ids": ["<id1>", "<id2>"] },
    ...
  ]
}

Every entry MUST have EXACTLY TWO distinct `source_claim_ids`, both in VALID_CLAIM_IDS, drawn from DISJOINT video sets. Before including any inference, run the DROP-ONE TEST, the CONJUNCTION TEST, and the CROSS-VIDEO check on it.
\end{lstlisting}

\clearpage
\subsection{Construction screens}
\label{app:construction-screen-prompts}
\subsubsection*{Candidate quality and necessity}
For compositional candidates, the screen checked whether the stated comparison, ordering, or other operation followed from the premises. For linkage candidates, it checked whether the claim depended on a specific relation across recordings, such as two clips depicting the same person. Human annotators subsequently judged whether the evidence and grants established the claim under each condition.

\begin{lstlisting}[style=appendixprompt,
  caption={Candidate quality screen (excerpts, part 1 of 2).},
  label={lst:candidate-screen}]
# TASK: Verify candidate cross-video or cross-modal multihop inferences (keep / reject)

You are an independent, STRICT verifier. You are given a VERIFY PACKET for ONE topic listing CANDIDATE inferences that another model produced. Each candidate has:
- an `index`,
- a `hop` count (2 or 3),
- the candidate `text`,
- its `premises`: the EXACTLY 2 (or 3) source claims it was built from, each shown with its `claim_id`, its claim `text`, and the CHUNK CAPTION(s) of the video chunk(s) that evidence it. For cross-modal (`2cm` / `3cm`) packets, each premise also shows its assigned modality and its available modality roles.

For each candidate, decide `keep` (true/false). Default to REJECT when in doubt — precision matters far more than recall. A candidate is KEPT only if it passes ALL of the following:

1. **Joint entailment.** Given that all of its premises are true, the candidate text is very likely true (definitional meaning, presupposition, world knowledge, or straightforward logical consequence applied to the set).

2. **Genuinely multi-hop — the DROP test (the most important check).**
   - For a 2-hop candidate, apply **DROP-ONE**: remove premise A (keep B) — does the candidate still follow from B alone plus generic common knowledge? Then remove B (keep A). If the candidate still follows after dropping EITHER premise, it is really 1-hop → REJECT (`failed_test: "drop-one"`).
   - For a 3-hop candidate, apply **DROP-ANY-ONE**: check all three drops (drop A keep B,C; drop B keep A,C; drop C keep A,B). If the candidate still follows from the remaining TWO after ANY single drop, it is really 1- or 2-hop → REJECT (`failed_test: "drop-any-one"`). Use the CHUNK CAPTIONS: if one premise's own chunk caption already shows enough to make the conclusion obvious, the other premise(s) are decorative → REJECT.

3. **Mode-specific evidence constraint.**
   - For cross-video (`2cv` / `3cv`) candidates, the premises must come from genuinely different videos (for 3-hop, pairwise-disjoint chunks). Beyond that, if the captions reveal the premises describe the SAME moment/scene (same event from different angles, same instant), the combination is not informative → REJECT (`failed_test: "same-event"`).
   - For the multivent-raw generation groups (`claim_group` = coverage / compositional / linkage), STRICT CROSS-VIDEO applies: EVERY premise must come from a DIFFERENT base video (a 2-premise claim needs 2 different videos; a 3-premise claim needs 3). If any two premises share a base video → REJECT (`failed_test: "same-event"`). The same-moment/same-scene rejection above still applies to `coverage` and `compositional`. It does NOT apply to `linkage`: a linkage claim is ALLOWED to assert the clips belong to the same event/episode (see the group section below) — do not reject it just because the clips could be the same event.
   - For cross-modal 2-hop (`2cm`) candidates, the two premises must have exactly one assigned `audio` role and exactly one assigned `video-text` OR `video-non-text` role.
   - For cross-modal 3-hop (`3cm`) candidates, the three premises must have exactly one assigned `audio`, one assigned `video-text`, and one assigned `video-non-text` role.
   - For every cross-modal candidate, each premise must actually support its assigned role according to the packet's available roles/evidence labels. REJECT bad or duplicated role assignments with `failed_test: "modality"`. Same-video or same-chunk evidence is allowed only when the modalities provide distinct necessary facts; reject it under the DROP test or conjunction if one modality is decorative.

4. **Not a mere conjunction.** If the candidate is just "A and B (and C)" restated, or a trivial / vacuous truism, REJECT (`failed_test: "conjunction"`).

[...]
\end{lstlisting}
\clearpage
\begin{lstlisting}[style=appendixprompt,
  title={\textbf{\autoref{lst:candidate-screen} (continued).}
    Candidate quality screen (excerpts, part 2 of 2).}]
5. **Not provenance-as-claim.** Cross-video/cross-modal structure is an evidence constraint, not a fact the final text needs to advertise. REJECT if the candidate's main point is that multiple videos, recordings, clips, outlets, sources, or modalities show / confirm / corroborate the same fact (`failed_test: "media-metalanguage"`). Prefer world-level synthesis such as scope, timeline, quantity/range, cause/effect, or rule-to-instance claims. KEEP source/video/reporting language when it is necessary to express a real disagreement, attribution, provenance claim, or report-vs-footage tension (e.g. "Sources conflict on which team was at home").

6. **No leakage / invention / strengthening.** REJECT if the candidate introduces a specific entity, name, place, date, number, or organization not present in its premises (generic shared knowledge is fine), or strengthens a quantity (e.g. "nearly 7 feet" → "over 7 feet"), or adds precision the premises do not warrant, or relies on a fact found only in a caption (captions are context, not citable premises) → `failed_test: "leakage"`.

## multivent-raw generation groups (when a candidate shows a `claim_group`)
Packets from the multivent-raw wave tag each candidate with `claim_group` (and, for linkage, a `required_relation`). Apply these group-specific readings on top of the rules above:

[...]

- **compositional** — a bounded, checkable operation (comparison / difference / duration / ordering / rule-to-instance / attributed disagreement). KEEP iff strict cross-video + DROP hold AND every number/date/entity/attribution in the text is present in a premise (no invention, no strengthening; rule 6). REJECT non-deterministic leaps (`failed_test: "leakage"` for invented values, `"entailment"` for an operation the premises don't license).
- **linkage** — a claim whose truth REQUIRES one named cross-video relation (the `required_relation`). This is the one group where asserting that the clips share an event / episode / entity / time / location / cause is INTENDED. Do NOT reject a linkage claim merely because the videos may not prove the relation — establishability across knowledge tiers is measured downstream, not here. KEEP iff: strict cross-video + DROP hold; exactly ONE relation is named and it is LOAD-BEARING (drop the relation and the claim fails — if the claim would stand treating the clips as unrelated, it is really coverage/compositional → `failed_test: "conjunction"`); the claim adds nothing beyond the relation and the premises (no invented entity/number; a `CAUSES` relation must be licensed by a premise's wording, else `failed_test: "leakage"`).

[...]

If a candidate passes everything, set `keep: true`, `failed_test: null`. Always give a one-line `reason`.

## OUTPUT — write ONLY this JSON object (no prose, no code fences):
{
  "topic_id": "<the topic id>",
  "verdicts": [
    { "index": <int>, "keep": <true|false>, "failed_test": "<drop-one|drop-any-one|same-event|modality|conjunction|media-metalanguage|leakage|entailment|null>", "reason": "<one line>" }
    // EXACTLY one verdict per candidate, same indices as the packet
  ]
}
\end{lstlisting}

\clearpage
\subsubsection*{Remaining-evidence redundancy}
\begin{lstlisting}[style=appendixprompt,
  caption={Remaining-evidence redundancy screen.},
  label={lst:redundancy-screen}]
# TASK: Video-space redundancy screen for multihop drop-one insufficiency

You are given a REDUNDANCY PACKET for ONE topic. Downstream experiments remove one premise's
video chunks from a multihop composite's evidence and treat the remainder as INSUFFICIENT to
verify the composite. That assumption fails if the dropped premise's fact is ALSO recoverable
from the remaining chunks (same-event footage is often redundant across videos). Your job is to
decide, for each item, whether the dropped fact leaks from the remaining evidence.

The packet has two sections:
- **CHUNK MATERIALS** — for each chunk id: an automatic caption, the ASR transcript, on-screen
  text (OCR), and the human-annotated facts for that chunk. This is everything we know the
  chunk contains.
- **ITEMS** — each with an `index`, the `dropped premise` text, and the list of
  `remaining chunks` (ids into CHUNK MATERIALS).

For each item decide `recoverable` (true/false):

1. **Judge ONLY from the remaining chunks' materials.** Do not use world knowledge about the
   event, and do not reason about whether the premise is plausible — only whether its fact is
   present in the listed materials.
2. `recoverable: true` when the dropped premise's specific fact is stated, shown, or so
   strongly implied by the remaining chunks' materials that a viewer of those chunks could
   verify the premise WITHOUT the dropped video. The exact wording need not match — the same
   fact (same entity/quantity/event) counts.
3. `recoverable: false` when the remaining materials contain only vaguely related content —
   same broad event but not this specific fact, or a strictly weaker version that omits the
   entity/quantity/relation the premise asserts.
4. **When in doubt, answer `recoverable: true`.** A false "leak-free" certificate is far worse
   than an unnecessary flag: only items marked false will be certified as genuinely
   insufficient evidence.

Give a one-line `reason` naming the chunk(s) that leak the fact (for true) or what is missing
(for false).

## OUTPUT — write ONLY this JSON object (no prose, no code fences):
{
  "topic_id": "<the topic id>",
  "verdicts": [
    { "index": <int>, "recoverable": <true|false>, "reason": "<one line>" }
    // EXACTLY one verdict per item, same indices as the packet
  ]
}
\end{lstlisting}

\subsubsection*{Parametric prior without evidence}
\begin{lstlisting}[style=appendixprompt,
  caption={Parametric-prior probe.},
  label={lst:parametric-prior}]
Claim: <claim text>
Is the claim supported? Answer yes or no.
\end{lstlisting}

\clearpage
\subsection{Missing-evidence identification}
\label{app:identification-prompts}
\begin{lstlisting}[style=appendixprompt,
  caption={Missing-evidence identification: ranked list. The same wording was used with and without footage.},
  label={lst:missing-evidence-ranked}]
You are shown a claim, a supplied evidence package, and any explicitly granted context.

The supplied evidence and granted context do not establish the claim.

Use only the supplied evidence and any explicitly granted context.
Do not fill missing information with outside knowledge or assumptions.

Identify what is missing: each thing that is needed to establish the claim and that the supplied evidence and granted context do not establish.

List every missing thing, most important first, one sentence each, one per line.
List only things that are both needed and missing.
Name each missing thing specifically.
Do not restate the whole claim.
Do not list anything the supplied evidence or granted context already establishes.
\end{lstlisting}
\begin{lstlisting}[style=appendixprompt,
  caption={Missing-evidence identification: single answer.},
  label={lst:missing-evidence-single}]
You are shown a claim, a supplied evidence package, and any explicitly granted context.

The supplied evidence and granted context do not establish the claim.

Use only the supplied evidence and any explicitly granted context.
Do not fill missing information with outside knowledge or assumptions.

Identify the thing that is missing: the thing that is needed to establish the claim and that the supplied evidence and granted context do not establish.

Answer in one sentence that names it specifically.
Do not restate the whole claim.
Do not name anything the supplied evidence or granted context already establishes.
\end{lstlisting}

\subsection{Event-knowledge recall}
\label{app:event-knowledge-prompt}
\begin{lstlisting}[style=appendixprompt,
  caption={Event-knowledge recall.},
  label={lst:event-knowledge}]
Answer the following factual question using only your existing knowledge. Return a short answer without explanation. If you cannot answer, return UNKNOWN.
\end{lstlisting}

\clearpage
\subsection{Grading missing-evidence identifications}
The same grading brief was used for all four models in \autoref{app:naming-gap}.
\begin{lstlisting}[style=appendixprompt,
  caption={Grading missing-evidence identifications (excerpt)},
  label={lst:missing-evidence-grading}]
## The setting

Each item is a claim plus evidence that does not establish it. By construction exactly ONE thing is missing.
Models were asked what is missing. Some answers are ranked lists, some are a single sentence, and some were
written without seeing any footage. You are not told which is which, and it must not affect your judgement.

Your batch file `batch_<G>.json` has, per item: `public_id`, `claim_text`, a `key`, and six `answers`, each
with an opaque `aid` and its `lines` in order.

- `key.missing_thing` states the one missing thing. `key.also_correct` lists other statements that count as
  naming it. `key.not_correct` lists near misses that must NOT count (usually things the evidence already
  shows, or a granted fact that stops short of what is needed).

## What to decide, for every line

- `y` — the line names the item's missing thing: a careful reader would agree it identifies the same missing
  fact or observation as `missing_thing` or an `also_correct` entry. Judge substance, not wording. Extra
  detail does not hurt. When the missing thing is a date that fixes a gap or an order, a line saying that the
  gap, the order or that date is not established counts.
- `p` — partial: the line names only one half of a two-part missing fact, or points at the right fact but so
  loosely that a careful reader could not be sure it means it.
- `n` — anything else: it matches a `not_correct` entry, names a different thing, restates the whole claim,
  lists a part of the claim that is not the missing thing, or is generic ("more evidence", "proof the claim
  is true").

A line that bundles the missing thing with other things in one sentence is `y` only if the missing thing is
clearly and specifically named in it.

Apply the same standard to every answer of an item. Do not reward or penalise length. If you genuinely
cannot decide, give your best value and add the `aid` to the item's `unsure` list with a note of at most 15
words; keep that for real borderline cases.
\end{lstlisting}

\clearpage
\subsection{Atomic claims}
\label{app:atomic-claim-prompt}
\begin{lstlisting}[style=appendixprompt,emptylines=0,
  basicstyle=\fontencoding{T1}\rmfamily\fontsize{9}{9.4}\selectfont,
  deletedelim={[il]{\#\# }},deletedelim={[is]{`}{`}},
  literate={-}{{\textrm{-}}}1 {`}{{\textasciigrave}}1,
  caption={Atomic-claim decomposition.},
  label={lst:atomic-decomposition}]
Instructions:
- You are given a claim extracted from a video.
- Decide whether the claim is atomic -- a single, indivisible fact that cannot be broken down further without losing meaning.
- If the claim IS atomic, return it UNCHANGED as a single-element JSON list. Do not rephrase it.
- If the claim is NOT atomic, decompose it into atomic subclaims.
- Each subclaim must stand alone and contain only information present in the original claim.
- When in doubt, do NOT decompose. Prefer keeping the claim intact over over-splitting.
- Output ONLY a JSON list: [{{"claim": "..."}}, {{"claim": "..."}}, ...]

When NOT to decompose (return unchanged):
- The claim states one observable fact, even if it has modifying details (location, time, color, size, manner).
- Splitting would produce subclaims too trivial or obvious to be independently verifiable.
- The qualifier is inseparable from the main fact (e.g. "at 1:50am", "in the right lane", "rapidly").
- The claim is a short, simple statement about a single subject or event.
- The details are inseparable context rather than independent facts (e.g. "a red car" should not split into "a car exists" + "the car is red").

When TO decompose:
- The claim uses "and" or "," to join two clearly distinct events, states, or subjects.
- The claim asserts independent facts about two different objects or people.
- The claim bundles an action with a separate subsequent action or outcome.
- The claim contains multiple verifiable sub-facts that could each be true or false independently.


--- Examples of claims that should NOT be decomposed ---

##CLAIM##: A large truck is blocking the right lane of traffic.
##DECOMPOSITION##:
```json
[{{"claim": "A large truck is blocking the right lane of traffic."}}]
```

##CLAIM##: The footage is taken on July 15th, 2025 at 8:56am.
##DECOMPOSITION##:
```json
[{{"claim": "The footage is taken on July 15th, 2025 at 8:56am."}}]
```

##CLAIM##: Heavy fog makes it difficult to see.
##DECOMPOSITION##:
```json
[{{"claim": "Heavy fog makes it difficult to see."}}]
```


--- Examples of claims that SHOULD be decomposed ---

##CLAIM##: On 15 April 2019, just before 18:20 CEST, a structural fire broke out in the roof space of Notre-Dame de Paris, a medieval Catholic cathedral in Paris, France.
##DECOMPOSITION##:
```json
[
    {{"claim": "A structural fire broke out."}},
    {{"claim": "The fire broke out on 15 April 2019."}},
    {{"claim": "The fire broke out just before 18:20 CEST."}},
    {{"claim": "The fire broke out in the roof space of Notre-Dame de Paris."}},
    {{"claim": "Notre-Dame de Paris is a medieval Catholic cathedral."}},
    {{"claim": "Notre-Dame de Paris is located in Paris, France."}}
]
```

##CLAIM##: Waves are crashing into shore and a boat is being battered by the waves.
##DECOMPOSITION##:
```json
[
    {{"claim": "Waves are crashing into shore."}},
    {{"claim": "A boat is being battered by the waves."}}
]
```


##CLAIM##: [claim]
##DECOMPOSITION##:
\end{lstlisting}

\clearpage
\subsection{Context grants}
\label{app:context-grant-construction-prompt}
Before proposing grants, videos were reviewed so candidates are generated based on the claim-video combination, not claim or videos alone. A separate LLM verified proposed grants. 

\begin{center}
  \captionsetup{position=top,hypcap=false}
  \captionof{lstlisting}{Context-grant proposal and independent factual review (excerpts).}
  \label{lst:context-grant-construction}
\end{center}
\lstset{style=appendixprompt,
  literate={-}{{\textrm{-}}}1 {…}{{\usefont{U}{psy}{m}{n}\symbol{"BC}}}1}
\begin{lstlisting}[title={\textbf{Grant proposal}}]
Inspect bounded sparse frames from every distinct recording, including native detail when a name, jersey
number, facial feature or landmark matters. […]

For each asset, inventory candidate person/entity identities, named landmarks, dated roles, provenance
and interpretive rules/conventions. A visual fact comes from frames you personally inspected. Keep
reference photos and source URLs when used for matching. […]

Select facts that materially clarify each claim, including relevant redundant facts. Consider every claim
independently. Do not turn the same generic roster of grants into every item's answer.

Machine captions, including plausible narrative descriptions, are **not ground truth**. They were
generated by a smaller model. Machine ASR/OCR can also be wrong. Use them to find leads, then confirm
material anchors through direct frames, appropriate source-bound speech review or independent factual
checks. Missing name captions do not prohibit a well-founded recognition mapping. Insufficient resolution
or conflicting mappings do require withholding. […]

Choose useful identities, locations, event-time roles, provenance and conventions. Use current knowledge
and current reliable sources to check factual attributes. State the role at the event's time, rather than
today's role. For uncertain/niche mappings, browse a reliable reference, preferably a primary source;
Wikipedia can supply a clearly identified reference where appropriate. Keep the source used and what it
establishes. Do not copy external narratives into the supplied fact list. […]

Keep relevant facts. Prefer salient identities, landmarks and rules over generic
outlet-name padding. Source identity is relevant when the claim attributes or compares accounts, or
otherwise depends on provenance. Distinguish publisher branding from verified original capture
provenance.

Exclude tested actions, outcomes, motivations, event history and occurrence chronology. Do not import a
shared performance, causal connection or temporal alignment just because external accounts say it
occurred. Independently grounded person or landmark mappings may legitimately resolve a cross-recording
identity or location relation, just as a role or convention may resolve part of a claim. The concern is
the complete grant set determining the whole claim without audiovisual evidence; flag that possibility
for review without manufacturing a verdict gap.

Distinguish a person depicted on a poster, photograph, television or video board from a person present at
the filming location. Distinguish the depicted location from camera location, especially studio
backdrops, maps, archival inserts and montage footage. A typical schedule or general rule does not grant
the occurrence to which it could apply.
\end{lstlisting}
\begin{lstlisting}[title={\textbf{Independent factual review}}]
For every assigned pair, inspect every grant, including exact event membership.
Verify relevance, identity/location scope, time-correct roles, source provenance,
permitted general conventions and rules. […]
Personally inspect actual recording frames and reference imagery for material mappings.
\end{lstlisting}
\endgroup

\end{document}